\documentclass[
  aps,
  prxquantum,
  twocolumn,
  superscriptaddress,
  longbibliography 
]{revtex4-2}

\usepackage[utf8]{inputenc}
\usepackage{graphicx} 
\usepackage{subcaption}
\usepackage{amsmath}
\usepackage{amssymb}
\usepackage{booktabs}
\usepackage{graphicx} 
\usepackage{siunitx}
\usepackage{hyperref}
\hypersetup{
  colorlinks,
  citecolor=blue,
  linkcolor=black,
  urlcolor=blue}
\usepackage{url}
\usepackage{comment}

\graphicspath{{figures/}}

\usepackage{pgf}

\newcommand{\meas}[0]{\mathbf{y}}
\newcommand{\state}[0]{\mathbf{x}}
\newcommand{\control}[0]{\mathbf{u}}
\newcommand{\param}[0]{\mathbf{p}}
\newcommand{\prcn}[0]{\mathbf{w}}
\newcommand{\measn}[0]{\mathbf{v}}
\newcommand{\dynA}[0]{\mathbf{A}}
\newcommand{\dynB}[0]{\mathbf{B}}
\newcommand{\dynC}[0]{\mathbf{C}}

\newcommand{\dynQ}[0]{\mathbf{Q}}
\newcommand{\dynK}[0]{\mathbf{K}}

\newcommand{\dynW}[0]{\mathbf{W}}
\newcommand{\dynN}[0]{\mathbf{N}}

\newcommand{\ddt}[0]{\frac{\mathrm{d}}{\mathrm{d}t}}

\newcommand{\cov}[0]{\boldsymbol{\Sigma}}
\newcommand{\stateTranMtr}[0]{\boldsymbol{\Phi}}
\newcommand{\cntrlGram}[0]{\mathbf{W}_c}
\newcommand{\obsGram}[0]{\mathbf{W}_o}

\newcommand{\paramvec}[0]{\mathbf{p}}
\newcommand{\efficiencymatr}[0]{\boldsymbol{\eta}}

\newcommand{\Reals}[0]{\mathbb{R}}
\newcommand{\Imaginaries}[0]{\mathbb{C}}

\newcommand{\eye}[0]{\mathbf{I}}

\newcommand{\unccov}[0]{\boldsymbol{\Psi}}
\newcommand{\excov}[0]{\boldsymbol{\Xi}}

\newcommand{\meastimetrace}[0]{\mathcal{Y}}

\newcommand{\denmatr}[0]{\hat{\boldsymbol{\rho}}}
\newcommand{\condenmatr}[0]{\hat{\boldsymbol{\rho}}_{\meastimetrace}}
\newcommand{\pptdenmatr}[0]{\denmatr^{\text{T}_B}_{AB}}
\newcommand{\hamil}[0]{\hat{H}}
\newcommand{\sopdet}[0]{\mathcal{D}}
\newcommand{\sopsto}[0]{\mathcal{H}}
\newcommand{\meffi}[0]{\eta}

\newcommand{\measop}[0]{\hat{L}}
\newcommand{\sympmatr}[0]{\boldsymbol{\Omega}}
\newcommand{\sympbase}[0]{\mathbf{S}}
\newcommand{\sympdiag}[0]{\boldsymbol{\nu}}
\newcommand{\sympeig}[0]{\nu}

\newcommand{\quadop}[0]{\hat{\mathbf{x}}}
\newcommand{\quadcov}[0]{\boldsymbol{\Sigma}}

\newcommand{\quadexp}[0]{\mathbf{x}}

\newcommand{\pptMatrix}[0]{\boldsymbol{\Delta}}

\newcommand{\hamilMatr}[0]{\mathbf{H}}
\newcommand{\hamilVec}[0]{\mathbf{d}}
\newcommand{\collapseVec}[0]{\mathbf{l}}
\newcommand{\collapseMatr}[0]{\mathbf{L}}

\newcommand{\posop}[0]{\hat{\mathbf{q}}_{\quadop}}
\newcommand{\impop}[0]{\hat{\mathbf{p}}_{\quadop}}

\newcommand{\negativity}[0]{\mathcal{N}}
\newcommand{\lognegativity}[0]{\mathcal{E}_{\negativity}}

\newcommand{\boltzconst}[0]{k_{\text{B}}}

\newcommand{\modparam}[0]{p}
\newcommand{\modparammatr}[0]{\mathbf{P}}
\newcommand{\massmatr}[0]{\mathbf{M}}
\newcommand{\stiffnessmatr}[0]{\mathbf{C}}
\newcommand{\couplingmatr}[0]{\mathbf{G}}
\newcommand{\dampmatr}[0]{\boldsymbol{\gamma}}
\newcommand{\backactionmatr}[0]{\boldsymbol{S}_{\text{ba}}}
\newcommand{\backactionpsd}[1]{S_{\text{ba{#1}}}}

\newcommand{\thermalmatr}[0]{\boldsymbol{S}_{\text{th}}}
\newcommand{\thermalpsd}[1]{S_{\text{th{#1}}}}

\newcommand{\measimpmatr}[0]{\boldsymbol{S}_{\text{imp}}}

\newcommand{\quadoptrans}[0]{\hat{\mathbf{z}}}
\newcommand{\quadoptransexp}[0]{\mathbf{z}}
\newcommand{\transmatr}[0]{\boldsymbol{\Lambda}}

\newcommand{\eigmin}[0]{\lambda_{\text{min}}}
\newcommand{\dif}[0]{\mathrm{d}}

\newcommand{\inv}[1]{#1^{-1}}
\newcommand{\trans}[1]{{#1}^{\mathrm{T}}}
\newcommand{\trace}[1]{\text{Tr}\left(#1\right)}
\newcommand{\invtrans}[1]{{#1}^{\mathrm{-T}}}
\newcommand{\matrsqr}[1]{#1^{\frac{1}{2}}}
\newcommand{\conj}[1]{{#1}^{*}}
\newcommand{\Exp}[1]{\mathbb{E}\left[#1\right]}
\newcommand{\ExpPhy}[1]{\langle#1\rangle}
\newcommand{\diag}[1]{\text{diag}\left(#1\right)}
\newcommand{\realPart}[1]{\text{Re}\left(#1\right)}
\newcommand{\imagPart}[1]{\text{Im}\left(#1\right)}
\newcommand{\adj}[1]{#1^{\dagger}}
\newcommand{\matrsqrt}[1]{#1^{\frac{1}{2}}}
\newcommand{\transsqrt}[1]{#1^{\frac{\mathrm{T}}{2}}}
\newcommand{\invsqrt}[1]{#1^{-\frac{1}{2}}}
\newcommand{\invtranssqrt}[1]{#1^{-\frac{\mathrm{T}}{2}}}

\newcommand{\textvecfour}[4]{\begin{bmatrix}#1&#2&#3&#4\end{bmatrix}}

\begin{document}
\preprint{APS/123-QED}
\title{Optimal nonequilibrium state preparation for bipartite Gaussian entanglement}

\author{Kaspar Schmerling}
 \email{schmerling@acin.tuwien.ac.at}
 \affiliation{Automation and Control Institute (ACIN), TU Wien, Gußhausstraße~27-29, 1040 Vienna, Austria}

\author{Klemens Winkler}
\affiliation{
Vienna Center for Quantum Science and Technology (VCQ), Faculty of Physics, University of Vienna, Boltzmanngasse~5, 1090 Vienna, Austria
}%
\author{Uro\v{s} Delic}
\affiliation{%
Vienna Center for Quantum Science and Technology (VCQ), Atominstitut, TU Wien, Stadionallee~2, 1020 Vienna, Austria
}%
\author{Andreas Kugi}
\affiliation{Automation and Control Institute (ACIN), TU Wien, Gußhausstraße~27-29, 1040 Vienna, Austria}%
\author{Andreas Deutschmann-Olek}%
 \email{deutschmann@acin.tuwien.ac.at}
\affiliation{Automation and Control Institute (ACIN), TU Wien, Gußhausstraße~27-29, 1040 Vienna, Austria}%
\date{\today}

\begin{abstract}
    Parametric driving and feedback control provide powerful means of preparing nonclassical states in continuously monitored quantum systems. However, even when the quantum state conditioned on the measurement record exhibits strong entanglement, averaging over measurement outcomes can render the resulting unconditional state separable. Preserving entanglement through feedback remains particularly challenging when experimental constraints limit the available actuation. Here, we develop a general framework for jointly optimizing parametric driving and measurement-based feedback in continuously monitored Gaussian quantum systems. By exploiting a variational characterization of symplectic eigenvalues, we formulate entanglement maximization as a deterministic optimal control problem. We demonstrate the approach on two examples. For two Coulomb-coupled levitated nanoparticles, we show that maximizing conditional entanglement can be detrimental to unconditional state preparation. Jointly optimized protocols overcome this limitation by sacrificing conditional entanglement to accommodate constraints on feedback actuation. This enables unconditional entanglement under experimentally accessible conditions at a detection efficiency of $35\%$, using a single feedback field acting on both particles. We further demonstrate the applicability of our framework to larger systems by optimizing bipartite entanglement in multimode star networks.
\end{abstract}

\maketitle
\section{Introduction}

Entangling macroscopic quantum systems is essential to testing quantum mechanics at increasingly large scales and as a resource for sensing and for laboratory probes of gravity \cite{bose2017spin,marletto2017gravitationally}. Many of the platforms pursuing this goal are continuously monitored Gaussian systems, from collective spins of atomic ensembles \cite{julsgaard2001experimental,thomas2021entanglement} and propagating microwave modes \cite{flurin2012generating} to clamped \cite{rossi2018measurement,kotler2021direct,mercier2021quantum} and levitated mechanical oscillators \cite{delic2020cooling,magrini2021real,tebbenjohanns2021quantum,rieser2022tunable} and the test masses of gravitational-wave detectors \cite{whittle2021approaching}. 
Such experiments are described by open quantum systems, where the system of interest is coupled to an environment that is continuously monitored. The resulting stochastic dynamics can be unraveled into a conditional state, which combines all the information available to an observer, and an unconditional state, which averages over the measurement outcomes. 

For linear dynamics and Gaussian noise, the conditional state is described by the quantum Kalman filter, whose covariance obeys a matrix Riccati equation \cite{belavkin1995quantum,edwards2005optimal,wiseman2009quantum}. Its entanglement is solely determined by the covariance matrix \cite{simon2000peres,weedbrook2012gaussian}.
Decoherence through thermal noise and measurement backaction adds classical uncertainty, referred to as excess noise in the following, to the quantum fluctuations. While this noise can mask the entanglement entirely \cite{genoni2016conditional}, measurement-based feedback can shape it by using the Kalman filter estimate, thereby bridging the gap between the conditional and unconditional state.\cite{mancini2007optimal,serafini2010determination,hofer2015entanglement,rudolph2022force,magrini2021real}. The canonical example is linear quadratic Gaussian (LQG) control, which combines the Kalman filter with an optimal linear feedback law \cite{wiseman2009quantum} under a quadratic cost function.

To generate unconditional entanglement, recent proposals have refined these strategies in two directions. In the steady state, LQG feedback using a cost function based on Einstein–Podolsky–Rosen (EPR)–type variances has been shown to achieve entanglement where conventional, energy-minimizing feedback cooling fails \cite{winkler2025steady}. Beyond the steady state, a time-dependent modulation of the interaction combined with feedback lets the unconditional entanglement approach the limit set by the conditional state at a much weaker interaction \cite{poddubny2024nonequilibrium}, an enhancement attributed to parametric resonances \cite{horovitz2026parametric} in line with earlier work on periodically modulated optomechanical systems \cite{mari2009gently,farace2012enhancing}.

These approaches show that both ingredients are needed: a parametric drive that generates strong conditional entanglement of an nonequilibrium state, and a feedback law that preserves it unconditionally. So far, however, the two have been designed separately. The main obstacle to optimizing entanglement directly is that the logarithmic negativity is determined by the symplectic eigenvalues of the partially transposed covariance matrix, nonsmooth functions of the state that neither fit standard optimal control formulations nor fall into the established realm of LQG control.

In this work, we present an optimal control method that maximizes bipartite Gaussian entanglement measured directly, while optimizing the parametric drive and the feedback law jointly. The key step is a variational characterization of the smallest symplectic eigenvalue as a trace minimization \cite{son2021computing,bhatia2015symplectic}, which yields a smooth objective for a deterministic optimal control problem, evaluated either at a single time or averaged over the drive period. Its constraints are the Riccati differential equation of the conditional state and the Lyapunov differential equation of the excess noise, while the periodic modulation of the system parameters, the drive period and a time-dependent feedback gain are decision variables \cite{bertsekas2012dynamic,anderson2005optimal}. The same formulation yields the optimal conditional entanglement, an upper bound against which every feedback configuration can be measured. Since the method only assumes linear dynamics, a quadratic Hamiltonian, and Gaussian noise, it applies to general continuously measured multimode Gaussian systems, independently of the physical coupling mechanism, and requires no problem-specific ansatz for either the drive or the feedback. For an arbitrary bipartition, it maximizes the entanglement of the least separable symplectic mode, a lower bound on the logarithmic negativity that coincides with it for all 1 vs. $N$ bipartitions of a system. It is therefore not restricted to optomechanics, but covers all the platforms mentioned above.

We illustrate the method on two charged levitated nanoparticles interacting via Coulomb forces, the setting of the state-of-the-art proposals above \cite{poddubny2024nonequilibrium,horovitz2026parametric}. The jointly optimized protocols bring the unconditional entanglement close to the conditional bound for the fully actuated case of two independent feedback fields and generate unconditional entanglement even with a single feedback field, the configuration most readily accessible in experiments. Furthermore, we show that the method can utilize asymmetries in the system to enhance the achievable unconditional entanglement.
Finally, we show that the method directly extends to multimode networks.

The paper is organized as follows. Section~\ref{sec:openQuantumSystems} introduces the dynamics of continuously measured Gaussian systems under feedback. Section~\ref{sec:entanglement} formulates the logarithmic negativity as a trace optimization problem and derives the conditional and unconditional optimal control problems. Section~\ref{sec:numerics} presents the numerical examples, and Section~\ref{sec:conclusion} concludes this article and discusses future directions.

\section{Open quantum systems} \label{sec:openQuantumSystems}
We rely on the concept of open quantum systems described in the formalism of stochastic master equations from which all results are derived. For a detailed introduction of the framework, see \cite{jacobs2014quantum, wiseman2009quantum}.
The evolution of an open quantum system, governed by its Hamiltonian operator $\hamil(t)$ and couplings to $s$ surrounding Markovian baths via the collapse operators $\measop_i(t)$, is given by the stochastic master equation (SME)
\begin{align} \label{eqn:SME}
        \dif \condenmatr(t) =&
            -\frac{i}{\hbar}\left[\hamil(t),\condenmatr(t)\right] \dif t+ \sum^{s}_{i=1} \sopdet[\measop_i(t)]\condenmatr(t) \dif t \nonumber\\
            & + \sum^{s}_{i=1}\sqrt{\meffi_i(t)}\sopsto[\measop_i(t)]\condenmatr(t)\dif W_i(t), 
\end{align}
which evolves the system's conditional density operator $\condenmatr(t)$ forward in time using the Wiener increment $\dif W_i$ with $\Exp{\dif W_i}=0$ and $(\dif W_i\dif W_j)=\delta_{ij}\dif t$. In this work, we focus exclusively on diffusive noise processes, jump processes are therefore neglected. The Lindblad superoperator $\sopdet$ acting on the density matrix describes the deterministic diffusion of information into the environment, whereas the Belavkin superoperator $\sopsto$ captures the stochastic back action effect of the measurement \cite{belavkin1995quantum}. Thereby, the superoperators have the form
\begin{equation} \label{eqn:BelavkinSuOp}
    \begin{array}{ccc}
    \sopdet[\measop]\denmatr&=& \measop\denmatr\adj{\measop} - \frac{1}{2}(\adj{\measop}\measop\denmatr + \denmatr\adj{\measop}\measop) \\
         \sopsto[\measop]\denmatr&=&\measop\denmatr + \denmatr\adj{\measop} - \trace{\denmatr(\measop + \adj{\measop})}\denmatr.
    \end{array}
\end{equation}
All bath channels $\measop_i$ are observed with measurement efficiency $\meffi_i\in[0,1]$, which quantifies the fraction of the total information dissipated into the bath that is accessible to the outside observer. Unmonitored channels are represented by $\meffi_i=0$. Conditioning this information on the assumed evolution of the system is known as quantum filtering \cite{wiseman2009quantum}, which continuously extracts information on the monitored system from the measurement increments given by
\begin{equation} \label{eqn:smeInnovation}
    \dif Y_i(t) =  \sqrt{\meffi_i(t)}\trace{\condenmatr(t)(\measop_i(t) + \adj{\measop}_i(t))}\dif t + \dif W_i(t),
\end{equation}
where $\dif W_i$ is the same stochastic increment as in (\ref{eqn:SME}).
Hence, for a given measurement record $\meastimetrace:=\{\meas(t)|t\in[0,T]\}$ where $\meas(t)=\trans{(Y_1,\ldots,Y_s)}$ is the vector of all measurement channels, one can obtain $\condenmatr(t)$ by integrating (\ref{eqn:SME}) with respect to the measurement record starting from some initial density operator $\denmatr(0)$.

\subsection{Driven Gaussian state dynamics} \label{sec:gaussDyn}
In the following, we assume that the Hamiltonian is at most quadratic in the pair of canonical conjugate observable operators of the form
\begin{equation} \label{eqn:quadHamil}
    \hamil(t) = \frac{1}{2}\trans{\quadop}\hamilMatr(t)\quadop + \trans{\quadop}\hamilVec(t)\control(t) + \trans{\control}(t)\adj{\hamilVec}(t)\quadop,
\end{equation}
where the $2n-$dimensional vector $\quadop$ summarizes all canonical conjugate pairs of operators of a system with $n$ bosonic modes, i.e., $\trans{\quadop}=\left(\trans{\hat{\mathbf{q}}}, \trans{\hat{\mathbf{p}}}\right)$ with $\hat{\mathbf{q}}$ and $\hat{\mathbf{p}}$ beeing the collected position and momentum quadratures of the bosonic modes. These must satisfy the canonical commutation relation $[\quadop,\trans{\quadop}] = i\hbar\sympmatr$, where $\sympmatr$ denotes the symplectic generator matrix \cite{weedbrook2012gaussian}
\begin{equation} \label{eqn:sympMatr}
    \sympmatr = \sympmatr_n=
        \begin{bmatrix}
            \mathbf{0} & \mathbf{I}_n \\
            -\mathbf{I}_n & \mathbf{0}
        \end{bmatrix}
\end{equation}
with $\mathbf{I}_n$ being the $n$-dimensional identity matrix. The real-valued vector $\control(t)\in\Reals^{m}$ represents a linear classical control parameter. Further, $\hamilVec(t)\in\Imaginaries^{2n\times m}$ is a complex matrix and $\hamilMatr(t)\in\Reals^{2n\times 2n}$ is a real symmetric matrix. In addition to the quadratic form of the Hamiltonian operator, we assume that all collapse operators $\measop_i$ can be expressed as linear maps in the canonical operators of the form $\measop_i = \trans{\collapseVec}_i(t)\quadop$ where $\collapseVec_i(t)\in\Imaginaries^{2n}$. Without loss of generality we absorb all time dependence into the time-varying vector $\param(t)$, i.e., $\hamilMatr(\param(t))$ or $\collapseVec_i(\param(t))$. To ease notation we will drop this explicit time dependence in the following unless it is necessary.

Such systems are known to preserve Gaussian states, characterized by a Gaussian Wigner function in phase space \cite{albarelli2024pedagogical} during evolution. Gaussian states are completely characterized by their first and second statistical moments, i.e., their mean vector given by $\quadexp = \trace{\quadop \condenmatr(t)}$ and their covariance matrix $\quadcov(t)=\frac{1}{2}\trace{\{(\quadop-\quadexp),\trans{(\quadop-\quadexp)}\}\condenmatr}$. To ensure the uncertainty principle, the Robertson-Schrödinger matrix inequality
\begin{equation} \label{eqn:robbertson_schroedinger_ineq}
    \quadcov + \frac{i\hbar}{2}\sympmatr\succeq \mathbf{0}
\end{equation}
must hold. Assuming a Gaussian initial density operator $\denmatr_0$, one can show that under the previous assumptions the density operator remains Gaussian for all future times \cite{jacobs2014quantum,zurek1993preferred}. 

Inserting the quadratic Hamiltonian (\ref{eqn:quadHamil}) and the linear collapse operators $\measop_i = \trans{\collapseVec}_i(t)\quadop$ into the SME (\ref{eqn:SME}) and the measurement equation (\ref{eqn:smeInnovation}) yields the stochastic differential equation of the mean
\begin{equation} \label{eqn:kalman_fwrd_mean}
    \dif\quadexp =  (\dynA\quadexp + \dynB\control)\dif t + (\quadcov\trans{\dynC} - \dynN)\matrsqr{\efficiencymatr}\dif \prcn,
\end{equation}
with initial condition $\quadexp(0)=\quadexp_0$. Here, $\dif \trans{\prcn}=(\dif W_1, \ldots, \dif W_s)$ is the vector of Wiener increments coming from \eqref{eqn:smeInnovation} that can be expressed via the differential measurement increment as $\dif\prcn = \dif\meas - \matrsqr{\efficiencymatr}\dynC\quadexp\dif t$. In the literature, this is usually referred to as the innovation process \cite{zhang2017prediction}. Analogously, the evolution of the covariance matrix obeys the well-known (deterministic) differential matrix Riccati equation
\begin{equation} \label{eqn:fwrd_riccati}
    \ddt \quadcov = \dynA\quadcov + \quadcov\trans{\dynA} + \dynQ - (\quadcov\trans{\dynC} - \dynN)\efficiencymatr\trans{(\quadcov\trans{\dynC} - \dynN)},
\end{equation}
where the initial condition $\quadcov(0)=\quadcov_0$ must obey  \eqref{eqn:robbertson_schroedinger_ineq}. The dynamics of the first and second moments above are related to the SME description by the real matrices
\begin{equation} \label{eqn:dynMatrices}
    \begin{array}{ll}
         \dynA= \sympmatr(\hamilMatr + \hbar\imagPart{\adj{\collapseMatr}\collapseMatr}), & \dynB = 2\sympmatr\realPart{\hamilVec}, \\
         \dynC = 2\realPart{\collapseMatr},&  \dynN = \hbar\sympmatr\trans{\imagPart{\collapseMatr}},\\
         \dynQ= \hbar^2\sympmatr \realPart{\adj{\collapseMatr}\collapseMatr}\trans{\sympmatr}, & \efficiencymatr = \diag{\eta_1,\ldots,\eta_s},
    \end{array}
\end{equation}
 with $\trans{\collapseMatr}= \left[\collapseVec_1,\ldots,\collapseVec_s\right]$, see \cite{zhang2017prediction}.  
These equations are of the same structure as the classical Kalman filter, even though they were derived in a different setting \cite{kalman_new_1961, belavkin1995quantum, edwards2005optimal}. Note that the uncertainty principle in quantum systems due to \eqref{eqn:robbertson_schroedinger_ineq} is always satisfied by the specific form of the matrices in \eqref{eqn:dynMatrices}.

Equations \eqref{eqn:kalman_fwrd_mean} and \eqref{eqn:fwrd_riccati} describe the evolution of the conditional density operator $\condenmatr$ in its Gaussian form.

\subsection{Measurement-based feedback control} \label{sec:quantumFeedback}
While the conditional covariance \eqref{eqn:fwrd_riccati} remains bounded if the dynamics matrices stay bounded and the system is observable (see Appendix~\ref{sec:observability}) \cite{anderson2005optimal}, several effects such as Hamiltonians that are not positive definite or time-varying evolution and measurement operators can cause the first moments to grow unboundedly, rendering the system potentially unstable \cite{dago2024stabilizing, mlynavr2026feedback}. To confine the system, we apply a linear feedback control law driven by the quantum filter's conditional mean estimate \cite{lewis2017optimal}
\begin{equation}\label{eqn:controlLaw}
    \control(t) = - \dynK(t)\quadexp(t),
\end{equation}
where $\dynK(t)\in\Reals^{m\times2n}$. Note that for a linear feedback law the closed-loop Hamiltonian \eqref{eqn:quadHamil} retains its quadratic structure, keeping the system strictly within the Gaussian regime \cite{edwards2005optimal}. Crucially, since this control law only affects \eqref{eqn:kalman_fwrd_mean}, it stabilizes the system without altering the second-order conditional statistics \eqref{eqn:fwrd_riccati}. A prominent example of such a control law is the so-called Linear Quadratic Regulator (LQR) which results from the solution of a quadratic optimization problem to determine an optimal control gain $\dynK$.

\begin{figure}[t]
    \centering
    \def\svgwidth{0.45\textwidth}
\begingroup%
  \makeatletter%
  \providecommand\color[2][]{%
    \errmessage{(Inkscape) Color is used for the text in Inkscape, but the package 'color.sty' is not loaded}%
    \renewcommand\color[2][]{}%
  }%
  \providecommand\transparent[1]{%
    \errmessage{(Inkscape) Transparency is used (non-zero) for the text in Inkscape, but the package 'transparent.sty' is not loaded}%
    \renewcommand\transparent[1]{}%
  }%
  \providecommand\rotatebox[2]{#2}%
  \newcommand*\fsize{\dimexpr\f@size pt\relax}%
  \newcommand*\lineheight[1]{\fontsize{\fsize}{#1\fsize}\selectfont}%
  \ifx\svgwidth\undefined%
    \setlength{\unitlength}{198.42519685bp}%
    \ifx\svgscale\undefined%
      \relax%
    \else%
      \setlength{\unitlength}{\unitlength * \real{\svgscale}}%
    \fi%
  \else%
    \setlength{\unitlength}{\svgwidth}%
  \fi%
  \global\let\svgwidth\undefined%
  \global\let\svgscale\undefined%
  \makeatother%
  \begin{picture}(1,0.71428571)%
    \lineheight{1}%
    \setlength\tabcolsep{0pt}%
    \put(0,0){\includegraphics[width=\unitlength,page=1]{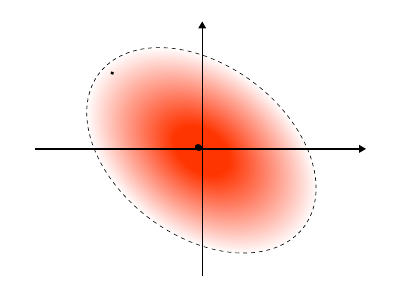}}%
    \put(0.39621595,0.55660078){\color[rgb]{0,0,0}\makebox(0,0)[lt]{\lineheight{1.25}\smash{\begin{tabular}[t]{l}$\quadcov(t)$\end{tabular}}}}%
    \put(0.67181611,0.26280094){\color[rgb]{0,0,0}\makebox(0,0)[lt]{\lineheight{1.25}\smash{\begin{tabular}[t]{l}$\excov(t)$\end{tabular}}}}%
    \put(0.70299911,0.44044971){\color[rgb]{0,0,0}\makebox(0,0)[lt]{\lineheight{1.25}\smash{\begin{tabular}[t]{l}$\unccov(t)$\end{tabular}}}}%
    \put(0.8743822,0.32781947){\color[rgb]{0,0,0}\makebox(0,0)[lt]{\lineheight{1.25}\smash{\begin{tabular}[t]{l}$q$\end{tabular}}}}%
    \put(0.50679935,0.63653264){\color[rgb]{0,0,0}\makebox(0,0)[lt]{\lineheight{1.25}\smash{\begin{tabular}[t]{l}$p$\end{tabular}}}}%
    \put(0,0){\includegraphics[width=\unitlength,page=2]{phase_space_states.pdf}}%
    \put(0.26229333,0.47288803){\color[rgb]{0,0,0}\makebox(0,0)[lt]{\lineheight{1.25}\smash{\begin{tabular}[t]{l}$\quadexp(t)$\end{tabular}}}}%
    \put(0.19088076,0.55700165){\color[rgb]{0,0,0}\makebox(0,0)[lt]{\lineheight{1.25}\smash{\begin{tabular}[t]{l}$\quadexp(0)$\end{tabular}}}}%
  \end{picture}%
\endgroup%

    \caption{Phase-space illustration of the covariance decomposition $\unccov(t)=\quadcov(t)+\excov(t)$. The black curve shows one realization of the conditional mean x(t), starting at $\quadexp(0)$. The blue ellipse represents the conditional covariance $\quadcov(t)$ centered at that realization’s mean $\quadexp(t)$. The yellow ellipse represents the covariance $\excov(t)$ of the conditional means across measurement records. The outer ellipse represents the unconditional covariance $\unccov(t)$.}
    \label{fig:phase_space_cov}
\end{figure}

Since the feedback control law \eqref{eqn:controlLaw} actively manipulates the trajectories of the first moments $\quadexp(t)$, it directly governs the stochastic properties of the ensemble of all individual trajectories. While the monitored conditional state $\condenmatr$ is fully characterized by the pair $(\quadexp, \quadcov)$, the total fluctuation of the ensemble of all possible measurement time traces is given by both, the fluctuation of every individual trajectory according to $\quadcov$ and on top of that the classical motion of the individual trajectories given by their dynamics. This ensemble of states is expressed by the so-called unconditional state $\denmatr=\Exp{\condenmatr}$ which averages over all possible individual measurement time traces $\meastimetrace$, therefore neglecting them. The fluctuation of the unconditional state can be expressed by the unconditional covariance matrix $\unccov(t)$ which itself can be decomposed into the conditional covariance and the excess noise covariance \cite{hofer2015entanglement}
\begin{equation} \label{eqn:cov_decomposition}
    \unccov(t) = \quadcov(t) + \excov(t),
\end{equation}
where $\excov(t)=\Exp{\quadexp(t)\trans{\quadexp}(t)}$ describes the classical-like spread of the conditional means over the ensemble of quantum trajectories \cite{hofer2015entanglement}. Implicitly, we assume $\Exp{\quadexp(t)}=\mathbf{0}$, which can always be achieved by choosing a proper frame of reference. This geometric relationship in phase space is illustrated in Fig.~\ref{fig:phase_space_cov}.

While $\quadcov(t)$ evolves via the deterministic Riccati equation \eqref{eqn:fwrd_riccati}, $\excov(t)$ is driven by the stochastic innovation process $\dif \prcn$ from \eqref{eqn:kalman_fwrd_mean}. Under the feedback law \eqref{eqn:controlLaw}, the closed-loop dynamics features an effective drift matrix $\dynA_{\text{cl}} = \dynA - \dynB\dynK$. Assuming the trajectory of $\quadexp$ is generated by \eqref{eqn:kalman_fwrd_mean}, the excess noise obeys the differential Lyapunov matrix equation \cite{wiseman2009quantum, hofer2015entanglement}
\begin{equation} \label{eqn:excess_lyapunov_detailed}
    \ddt \excov = \dynA_{\text{cl}}\excov + \excov\trans{\dynA_{\text{cl}}} + (\quadcov\trans{\dynC} - \dynN)\efficiencymatr\trans{(\quadcov\trans{\dynC} - \dynN)},
\end{equation}
where the first two terms describe the deterministic drift from the controller, and the final term quantifies the noise fed back into the system caused by the remaining uncertainty of the conditional quantum state. Consequently, the excess noise is fundamentally limited by the quality of the underlying measurement \cite{wiseman2009quantum}.

\section{Bipartite Gaussian entanglement} \label{sec:entanglement}
In this work, we are interested in bipartite entanglement between two bosonic subsystems $A$ and $B$ of a multimode quantum system, with $n_A$ and $n_B$ modes, respectively. Due to the restriction to Gaussian systems, all entanglement properties are fully determined by the (conditional) covariance matrix of the state. Bipartite entanglement in Gaussian states can be detected by the Peres-Horodecki-Simon (PHS) criterion \cite{simon2000peres}: if the subsystems are separable, the partial transpose $\pptdenmatr$ of their joint density matrix is again a valid density matrix, i.e., it has only non-negative eigenvalues. Positivity of the partial transpose (PPT) is thus a necessary condition for separability, and violation of this condition is sufficient to establish entanglement for any bipartition. For $1\times N$ bipartitions, i.e., if $n_A=1$ or $n_B=1$, PPT is also sufficient for separability \cite{simon2000peres,werner2001bound}.

The partial transposition of the density matrix regarding one subsystem (i.e., $B$) corresponds to the sign flip of all instances of one canonical quadrature in their phase space distribution, which can directly be translated to the description of the state by its covariance matrix. For an $n$-mode Gaussian state $\trans{\quadop}=\left(\trans{\hat{\mathbf{q}}}_A,\trans{\hat{\mathbf{q}}}_B,\trans{\hat{\mathbf{p}}}_A,\trans{\hat{\mathbf{p}}}_B\right)$ with covariance matrix $\cov$, the PHS criterion states that, if the state is separable,
\begin{equation} \label{eqn:sympIneq}
    \Tilde{\quadcov} + \frac{i\hbar}{2}\sympmatr \succeq \mathbf{0},
\end{equation}
must hold, where $\Tilde{\cov}=\pptMatrix\cov\pptMatrix$ represents the corresponding covariance matrix associated with the partially transposed density matrix and $\pptMatrix=\diag{\eye_{n_A},\eye_{n_B},\eye_{n_A},-\eye_{n_B}}$ represents a mirror reflection of one phase space quadrature for subsystem $B$. 

Further, any $n$-mode Gaussian state can be transformed by symplectic operations $\sympbase$ into its Williamson diagonal form \cite{williamson1936algebraic} $\quadcov=\trans{\sympbase}\sympdiag\sympbase$, with $\sympdiag=\diag{\sympeig_1,\ldots,\sympeig_n,\sympeig_1,\ldots,\sympeig_n}$. The set of all symplectic eigenvalues $\{\sympeig_i\}$ is called the symplectic spectrum of $\quadcov$. The symplectic eigenvalues must fulfill the condition $\sympeig_i\geq\frac{\hbar}{2}$, following from the Robertson-Schrödinger inequality \eqref{eqn:robbertson_schroedinger_ineq} ensuring positivity of the density matrix associated with $\quadcov$. For a pure Gaussian state, $\sympeig_i=\frac{\hbar}{2}$ for all i. For a mixed Gaussian state, at least one $\sympeig_i$ exceeds $\frac{\hbar}{2}$.

Denoting the symplectic spectrum of the partially transposed covariance matrix $\Tilde{\quadcov}$ by $\{\Tilde{\sympeig}_i\}$, it follows from the symplectic structure of \eqref{eqn:sympIneq} that the PHS criterion is equivalent to $\Tilde{\sympeig}_i\geq\frac{\hbar}{2}$ for all $i$. Hence, if the minimal symplectic eigenvalue of the partially transposed covariance matrix fulfills $\Tilde{\sympeig}_{\text{min}}<\frac{\hbar}{2}$, then the PHS criterion is violated; the state is not separable and therefore entangled, for any bipartition \cite{serafini2004entanglement}. For $1\times N$ bipartitions, at most one $\Tilde{\sympeig}_i$ can lie below $\frac{\hbar}{2}$, and $\Tilde{\sympeig}_{\text{min}}\geq\frac{\hbar}{2}$ implies separability \cite{adesso2007entanglement,lami2018gaussian}.

To quantify the entanglement in continuous variable systems, the logarithmic negativity is an entanglement monotone \cite{plenio2005logarithmic}. For Gaussian states it is given by the symplectic eigenvalues of $\Tilde{\quadcov}$ below $\frac{\hbar}{2}$ as $-\sum_{i:\,\Tilde{\sympeig}_i<\hbar/2}\log(2\Tilde{\sympeig}_i/\hbar)$ \cite{serafini2004entanglement,adesso2007entanglement}. In this work, we use the contribution of the least separable symplectic mode,
\begin{equation} \label{eqn:logNegativity}
    \lognegativity(\cov) = -\log\left(\frac{2\Tilde{\sympeig}_{\text{min}}}{\hbar}\right),
\end{equation}
which is a lower bound on the logarithmic negativity whenever it is positive, and coincides with the (unclipped) logarithmic negativity whenever at most one $\Tilde{\sympeig}_i$ lies below $\frac{\hbar}{2}$, in particular for all $1\times N$ bipartitions. Both examples in Sec.~\ref{sec:numerics} are of this type, and we refer to $\lognegativity$ as the logarithmic negativity in the following. For $\lognegativity>0$ the state is entangled and $\lognegativity$ quantifies the amount by which \eqref{eqn:sympIneq} is violated; for $\lognegativity\le0$ the state satisfies the PHS criterion, which for $1\times N$ bipartitions means that it is separable.

\subsection{Trace optimization principles}
Calculation of the eigenvalues of square matrices is one of the most abundant problems in modern physics and engineering. However, closed-form solutions to the eigenvalue problem of general matrices are only possible for up to four dimensions \cite{mirsky2012introduction}. Further, optimization of the eigenvalues through direct solution algorithms can cause problems due to the high nonconvexity of the problem.

However, one can also frame the eigenvalue problem itself as an optimization problem resulting from the Courant-Fischer-Weyl minimax principle \cite{teschl2014mathematical}. In particular, the problem of finding the sum of the $k$ smallest eigenvalues of a real symmetric matrix $\mathbf{R}\in\Reals^{2n\times 2n}$ can be formulated as the solution to the optimization problem
\begin{equation} \label{eqn:eigvalopt}
\begin{array}{ccl}
     \sum_{i=1}^{k} \lambda_i &= \min\limits_{\mathbf{U}\in\mathbb{R}^{2n\times k}}  &   \trace{\trans{\mathbf{U}}\mathbf{R} \mathbf{U}} \\
     &\text{s.t.} &\trans{\mathbf{U}}\mathbf{U} = \eye_k
\end{array}
\end{equation}
with $\mathbf{U}\in \Reals^{2n\times k}$, whose columns are orthonormal, and the identity $\eye_k$ of size $k \leq 2n$. That is, the sum of the $k$ smallest eigenvalues $\{\lambda_i\}_{i=1}^{k}$ of $\mathbf{R}$ can be found by minimizing the trace expression over the set of matrices with orthonormal columns. Equivalently, we could maximize it to find the sum of the $k$ largest eigenvalues \cite{horn1994topics}. 

 This procedure has been generalized to the case of finding the symplectic eigenvalues of a positive definite matrix \cite{bhatia2015symplectic,liang2023generalizing, son2021computing}. Recalling the form of the symplectic generator matrix from \eqref{eqn:sympMatr}, we can define a matrix $\sympbase_{2k}\in \Reals^{2n\times 2k}$ that we call a reduced symplectic frame of $\quadcov$, whereby
 \begin{equation}
     \trans{\sympbase}_{2k} \sympmatr_{n} \sympbase_{2k} = \sympmatr_{k}
 \end{equation}
with $k\leq n$, must hold. Then, for symmetric positive definite matrices $\cov$, there exists $\sympbase_{2k}\in \Reals^{2n\times 2k}$ such that
\begin{equation}
    \trans{\sympbase}_{2k}\cov\sympbase_{2k} = \sympdiag_{2k}
\end{equation}
where $\sympdiag_{2k}=\diag{\sympeig_1,\ldots,\sympeig_{k},\sympeig_1,\ldots,\sympeig_{k}}$ is a diagonal matrix of an ordered subset of pairs of the symplectic eigenvalues of $\quadcov$. Now, it is remarkable that the optimization problem stated in (\ref{eqn:eigvalopt}) can be adopted as
\begin{equation} \label{eqn:sympeigvalopt}
\begin{array}{ccl}
     \sum_{i=1}^{k} 2\sympeig_i &= \min\limits_{\sympbase_{2k}\in\mathbb{R}^{2n\times 2k}}  &   \trace{\trans{\sympbase}_{2k}\cov \sympbase_{2k}} \\
     &\text{s.t.} &\trans{\sympbase}_{2k} \sympmatr_n \sympbase_{2k} = \sympmatr_{k}
\end{array}
\end{equation}
to find the sum of minimal symplectic eigenvalues of a positive definite matrix. Here it is important to note that the symplectic frame $\sympbase_{2k}$ is not unique regarding the symplectic eigenvalues, but the objective function has a unique minimum \cite{son2021computing}.

Applying \eqref{eqn:sympeigvalopt} with $k=1$ to the partially transposed covariance matrix $\tilde{\quadcov}$ gives $2\tilde{\sympeig}_{\min}$ as the minimum trace. Since the logarithm is strictly increasing, $\lognegativity(\quadcov)$ in \eqref{eqn:logNegativity} is the optimal value of the following problem
\begin{equation} \label{eqn:log_neg_opt}
    \begin{array}{ccl} 
         -\lognegativity(\quadcov) &= \min\limits_{\sympbase_{2}\in\mathbb{R}^{2n\times 2}}  &   \log\left(\frac{1}{\hbar}\trace{\trans{\sympbase}_{2}\pptMatrix\cov\pptMatrix\sympbase_{2}}\right) \\
     &\text{s.t.} &\trans{\sympbase}_{2} \sympmatr_n \sympbase_{2} = \sympmatr_{1}
    \end{array}
\end{equation}

\subsection{Conditional bipartite entanglement optimization}
With these results, we can build a framework for the dynamic optimization of bipartite entanglement in Gaussian systems.  
Following the derivation of the conditional quantum state (\ref{eqn:fwrd_riccati}) and symplectic eigenvalue problem in its variational form (\ref{eqn:log_neg_opt}) we can formulate the problem of maximizing the nonequilibrium entanglement of a bipartite Gaussian system as a deterministic dynamic optimization problem. Thereby, we aim to find dynamic protocols in the time-varying vector $\{\paramvec(t)|t\in[0,T]\}$ to generate maximally entangled non-equilibrium states for any predefined bipartition into two subsystems. In this work we will focus on the design of periodic protocols (i.e. $\quadcov(0)=\quadcov(T)$), the framework however is also applicable to the design in non-periodic frames.

The problem is now stated such that it finds a trajectory of the conditional covariance matrix $\{\quadcov(t)|t\in[0,T]\}$ depending on $\paramvec(t)$ so that the $-\lognegativity(\quadcov)$ of the covariance matrix is minimized over the trajectory. However, there are two different settings in which we could apply the optimization. Either we are interested in the maximally achievable entanglement at a single time instant of the trajectory, or we would like to optimize the average entanglement over the whole trajectory. The framework allows both; however, the corresponding cost functionals vary slightly. Hence, the optimization problem reads as
\begin{equation} \label{eqn:CondEntOpt}
\begin{array}{cl}
        \min\limits_{\sympbase_2,\paramvec(t),T}  &   J(\quadcov)^{*} \\
        \text{s.t.} &\trans{\sympbase}_2 \sympmatr_n \sympbase_2 = \sympmatr_1 \\
                    & \ddt \quadcov = \mathbf{f}(\quadcov(t), \paramvec(t)) \quad \text{from \eqref{eqn:fwrd_riccati}} \\
                    & \quadcov_0 = \quadcov_T, \quad  \quadcov_0 + \frac{i\hbar}{2}\sympmatr\succ \mathbf{0} \\
                    & \paramvec(t) \in \mathcal{P}, \quad T > 0
                
    \end{array}
\end{equation}
whereby $J(\quadcov)^{*}$ is replaced by one of two expressions
\begin{subequations}
\label{eq:log_neg_costs}
\begin{align}
    J(\quadcov)^{\text{s}} &= \log\left(\frac{1}{\hbar}\trace{\trans{\sympbase}_2\pptMatrix\quadcov(T)\pptMatrix  \sympbase_2}\right) \label{eqn:ent_cost_singular} \\
    J(\quadcov)^{\text{avg}} &= \frac{1}{T}\int_{0}^{T}\log\left(\frac{1}{\hbar}\trace{\trans{\sympbase}_2(t)\pptMatrix\quadcov(t)\pptMatrix  \sympbase_2(t)}\right)\dif t. \label{eqn:ent_cost_integral}
\end{align}
\end{subequations}
to either maximize the logarithmic negativity $\lognegativity(\quadcov(T))$ at the terminal instant or the average logarithmic negativity over the whole trajectory $\langle\lognegativity(\quadcov(t))\rangle_{0}^{T}$. Since the protocol is periodic and its phase is free, the terminal instant $t=T$ is, without loss of generality, the instant at which the entanglement peaks; we therefore refer to \eqref{eqn:ent_cost_singular} as the peak cost and to \eqref{eqn:ent_cost_integral} as the time-averaged cost. In the latter case the base we optimize over also becomes a time-dependent variable $\sympbase_2\to \sympbase_2(t)$. We restrict our parameter trajectories to be part of the set $\mathcal{P} \subset \Reals^{d}$ which is defined by the details of the experiment such as finite actuator capabilities. Further, the length of the timeframe $T$ also becomes a decision variable as the parameter modulation $\paramvec(t)$ changes the effective dynamics of the problem and hence, it is not trivial which length of the timeframe to choose.

This optimization problem is in general non-convex, so finding a solution does not imply global optimality. However, since the problem of finding the minimal symplectic eigenvalue is decoupled from finding an admissible trajectory and the logarithm is strictly increasing, it can be guaranteed that \eqref{eqn:CondEntOpt} with \eqref{eqn:ent_cost_singular} or \eqref{eqn:ent_cost_integral} maximizes the logarithmic negativity for every trajectory candidate. This is easy to verify for the peak cost. For more details we refer to Appendix~\ref{app:integral_cost}.

\subsection{Unconditional optimization}
While parametric modulation can be utilized to enhance entanglement, it also inherently changes and excites the system dynamics that ultimately may induce dynamical instabilities. This necessitates simultaneous feedback control to maintain bounded fluctuations. Beyond stabilization, feedback must suppress fluctuations of the conditional means sufficiently to preserve entanglement in the unconditional state. Conventional cooling-type cost functions target the overall energy, but need not adequately suppress excess noise in the quadratures relevant to entanglement \cite{winkler2025steady}. Consequently, quantum correlations present in the conditional state can remain masked by excess noise in the unconditional covariance reconstructed from measurement data. We therefore optimize entanglement directly in the unconditional covariance $\unccov(t)$ by jointly determining the parametric modulation $\paramvec(t)$ and the feedback gain $\dynK(t)$ in \eqref{eqn:controlLaw}. 
Hence, the problem of finding the optimal unconditional trajectory becomes
\begin{equation} \label{eqn:UncEntOpt}
\begin{array}{cl}
     \min\limits_{\sympbase_2,\dynK(t),\paramvec(t),T}  & J(\unccov)^{*} + J(\excov,\dynK)^{\text{lqr}}\\
     \text{s.t.} &\trans{\sympbase}_2\sympmatr_n \sympbase_2 = \sympmatr_1 \\
                & \ddt \quadcov = \mathbf{f}(\quadcov(t), \paramvec(t)) \quad \text{from \eqref{eqn:fwrd_riccati}}\\
                & \ddt \excov = \mathbf{g}(\excov(t), \quadcov(t), \paramvec(t), \dynK(t)) \quad \text{from \eqref{eqn:excess_lyapunov_detailed}} \\
                & \quadcov_0 = \quadcov_T,\quad  \quadcov_0 + \frac{i\hbar}{2}\sympmatr\succ \mathbf{0} \\
                & \excov_0 = \excov_T  \succ \mathbf{0}\\
                & \paramvec(t) \in \mathcal{P}, \quad T>0
\end{array}
\end{equation}
where we replace $\quadcov$ by $\unccov$ in \eqref{eq:log_neg_costs}. Further we define a second cost term
\begin{equation}
    J(\excov,\dynK)^{\text{lqr}} = \frac{1}{T}\int_{0}^{T}\trace{\left(\dynW_{\quadexp}+\trans{\dynK(t)}\dynW_{\control}\dynK(t)\right)\excov(t)}\dif t
\end{equation}
with $\dynW_{\quadexp}\succeq\mathbf{0}$ and $\dynW_{\control}\succ\mathbf{0}$ and $\dynK(t)$ as an optimization variable to represent an LQR-type cost functional that penalizes excess noise and control energy to act as regularization for the state and control not to grow unboundedly.

Also this problem either maximizes the peak unconditional logarithmic negativity $\lognegativity(\unccov(T))$ or its average over the whole trajectory $\langle\lognegativity(\unccov(t))\rangle_0^{T}$ depending on the chosen cost \eqref{eq:log_neg_costs}. Thereby, the dynamics of the excess noise must obey \eqref{eqn:excess_lyapunov_detailed} with the initial condition $\excov(0)=\excov_0\succ \mathbf{0}$.

This joint design effectively balances the generation of conditional entanglement against the ability of the available feedback action to suppress the influence of excess noise.

\section{Numerical Examples} \label{sec:numerics}
In this Section, we illustrate the proposed optimal control method to prepare non-equilibrium quantum states at two simulation examples.  First, we apply it to a state-of-the-art macroscopic quantum experiment of two levitated nanoparticles coupled by Coulomb interaction, proposed in \cite{rudolph2022force, poddubny2024nonequilibrium,horovitz2026parametric}. We show that the method synthesizes the parametric drive protocol and the feedback law jointly, a design task for which scans over drive parameters are impractical, since the search space grows exponentially with the number of parameters. Since the method does not require certain symmetries, it also allows us to explore regions of the parameter space that existing protocols cannot address, such as strongly imbalanced masses.
Second, we show that the method applies directly to larger systems. To this end, we use it to find optimal non-equilibrium protocols for conditional and unconditional entanglement of different sets of particles interacting in a star-like topology.

\subsection{Coupled particles in optical tweezers}
In the following example, we will apply our method to the  experimental setup in \cite{poddubny2024nonequilibrium}. There, the authors consider two particles with masses $m_i$, $i\in\{1,2\}$, trapped in two one-dimensional optical tweezers whose power can be modulated over time. For low energies, particles in optical tweezers are well approximated by harmonic oscillators. Hence, the system is modeled as harmonic oscillators with time-dependent mechanical stiffness $c_i(1+\modparam^{c}_{i}(t))$, where the parametric inputs $\modparam^{c}_{i}(t)$ describe the normalized modulation strength that is proportional to the tweezer's laser power. The canonical conjugate pairs of operators are set to $\trans{\quadop}=(\trans{\posop}, \trans{\impop})$.

Both particles carry excess charges $Q_i$, which results in  Coulomb interaction that is well approximated by the quadratic Hamiltonian $\hamil_{\text{int}}= \frac{1}{2}g(t)(\hat{q}_{\quadop,1}-\hat{q}_{\quadop,2})^2$ with the time-dependent coupling $g(t)=g_0(1+\modparam^{g}(t))$ due to the adjustable transversal distance of the two particles. 
Furthermore,  the charged particles can be steered by time-dependent external electric fields $E_j(t)$. The feedback Hamiltonian acting on particle $i$ is $\hat H_{\mathrm{fb},i}(t)=-Q_iE_j(t)\hat q_{\quadop,i}=-b_i u_j(t)\hat q_{\quadop,i}$. In the single-field configuration, $j=1$ for both particles, so the same field acts on both. In the dual-field configuration, $j=i$, so each particle is controlled by an independent field. We denote these configurations by the superscripts $s$ and $d$, respectively.
For this example, the control-coupling matrix $\hamilVec$ is real and is chosen such that the linear control term in \eqref{eqn:quadHamil} reproduces the feedback Hamiltonians above.

The system Hamiltonian \eqref{eqn:quadHamil} thus is given by
\begin{equation} \label{eqn:mechamnical_hamil}
    \hamil_{\quadop} = \frac{1}{2}\trans{\posop}\stiffnessmatr(t)\posop + \frac{1}{2}\trans{\impop}\inv{\massmatr}\impop + 2\trans{\quadop}\hamilVec\control(t).
\end{equation}
The time-dependent stiffness matrix can be written as $\stiffnessmatr(t)=\stiffnessmatr_0(\eye + \modparammatr^{c}(t)) + \couplingmatr_0(1 + \modparam^{g}(t))$ where $\stiffnessmatr_0$ is the diagonal constant base stiffness, $\couplingmatr_0 = g_0\begin{bmatrix}1 & -1\\ -1 & 1\end{bmatrix}$ is the constant coupling matrix, and the diagonal matrix $\modparammatr^{c}(t)$ summarizes the stiffness modulations.
For normalization and scaling, we introduce the symplectic phase space transformation $\quadop=\transmatr\quadoptrans$, which normalizes the phase space operators to an arbitrary reference frequency $\Omega_0$, e.g., the lowest eigenfrequency of the system. A more detailed description of the normalization is given in Appendix~\ref{sec:app_phase_space_normalization}. The particles experience decoherence due to gas collisions, and backaction from continuous position measurements by photons scattering off the particles into free space, proportional to the trapping laser power and therefore $\modparam^{c}_i(t)$ \cite{tebbenjohanns2019optimal}.
\begin{figure}[t]
    \centering
    \def\svgwidth{0.45\textwidth}
\begingroup%
  \makeatletter%
  \providecommand\color[2][]{%
    \errmessage{(Inkscape) Color is used for the text in Inkscape, but the package 'color.sty' is not loaded}%
    \renewcommand\color[2][]{}%
  }%
  \providecommand\transparent[1]{%
    \errmessage{(Inkscape) Transparency is used (non-zero) for the text in Inkscape, but the package 'transparent.sty' is not loaded}%
    \renewcommand\transparent[1]{}%
  }%
  \providecommand\rotatebox[2]{#2}%
  \newcommand*\fsize{\dimexpr\f@size pt\relax}%
  \newcommand*\lineheight[1]{\fontsize{\fsize}{#1\fsize}\selectfont}%
  \ifx\svgwidth\undefined%
    \setlength{\unitlength}{198.42519685bp}%
    \ifx\svgscale\undefined%
      \relax%
    \else%
      \setlength{\unitlength}{\unitlength * \real{\svgscale}}%
    \fi%
  \else%
    \setlength{\unitlength}{\svgwidth}%
  \fi%
  \global\let\svgwidth\undefined%
  \global\let\svgscale\undefined%
  \makeatother%
  \begin{picture}(1,0.85714286)%
    \lineheight{1}%
    \setlength\tabcolsep{0pt}%
    \put(0,0){\includegraphics[width=\unitlength,page=1]{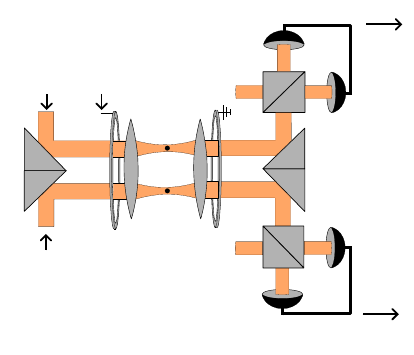}}%
    \put(0.23454623,0.63853576){\color[rgb]{0,0,0}\makebox(0,0)[lt]{\lineheight{1.25}\smash{\begin{tabular}[t]{l}$u$\end{tabular}}}}%
    \put(0.09511663,0.64224258){\color[rgb]{0,0,0}\makebox(0,0)[lt]{\lineheight{1.25}\smash{\begin{tabular}[t]{l}$\modparam^{c}_1$\end{tabular}}}}%
    \put(0.90077133,0.04285181){\color[rgb]{0,0,0}\makebox(0,0)[lt]{\lineheight{1.25}\smash{\begin{tabular}[t]{l}$y_2$\end{tabular}}}}%
    \put(0.8856523,0.81988515){\color[rgb]{0,0,0}\makebox(0,0)[lt]{\lineheight{1.25}\smash{\begin{tabular}[t]{l}$y_1$\end{tabular}}}}%
    \put(0.09410453,0.21539814){\color[rgb]{0,0,0}\makebox(0,0)[lt]{\lineheight{1.25}\smash{\begin{tabular}[t]{l}$\modparam^{c}_2$\end{tabular}}}}%
    \put(0,0){\includegraphics[width=\unitlength,page=2]{experimental_setup_example.pdf}}%
    \put(0.41763533,0.44106332){\color[rgb]{0,0,0}\makebox(0,0)[lt]{\lineheight{1.25}\smash{\begin{tabular}[t]{l}$\modparam^{g}$\end{tabular}}}}%
    \put(0,0){\includegraphics[width=\unitlength,page=3]{experimental_setup_example.pdf}}%
  \end{picture}%
\endgroup%

    \caption{Schematic depiction of the optomechanical entanglement experiment \cite{poddubny2024nonequilibrium, horovitz2026parametric}: Two charged particles trapped in optical tweezers interact via Coulomb forces. The parametric inputs $p_i^{c}$ modulate the trap stiffnesses, while $p^{g}$ denotes modulation of the Coulomb coupling $g(t)$, as indicated by the vertical double arrow. Electrostatic feedback forces $u$ act on one or both particles, and the available position measurements are denoted by~$y_i$.}
    \label{fig:experimental_setup}
\end{figure}
\begin{figure*}[ht!]
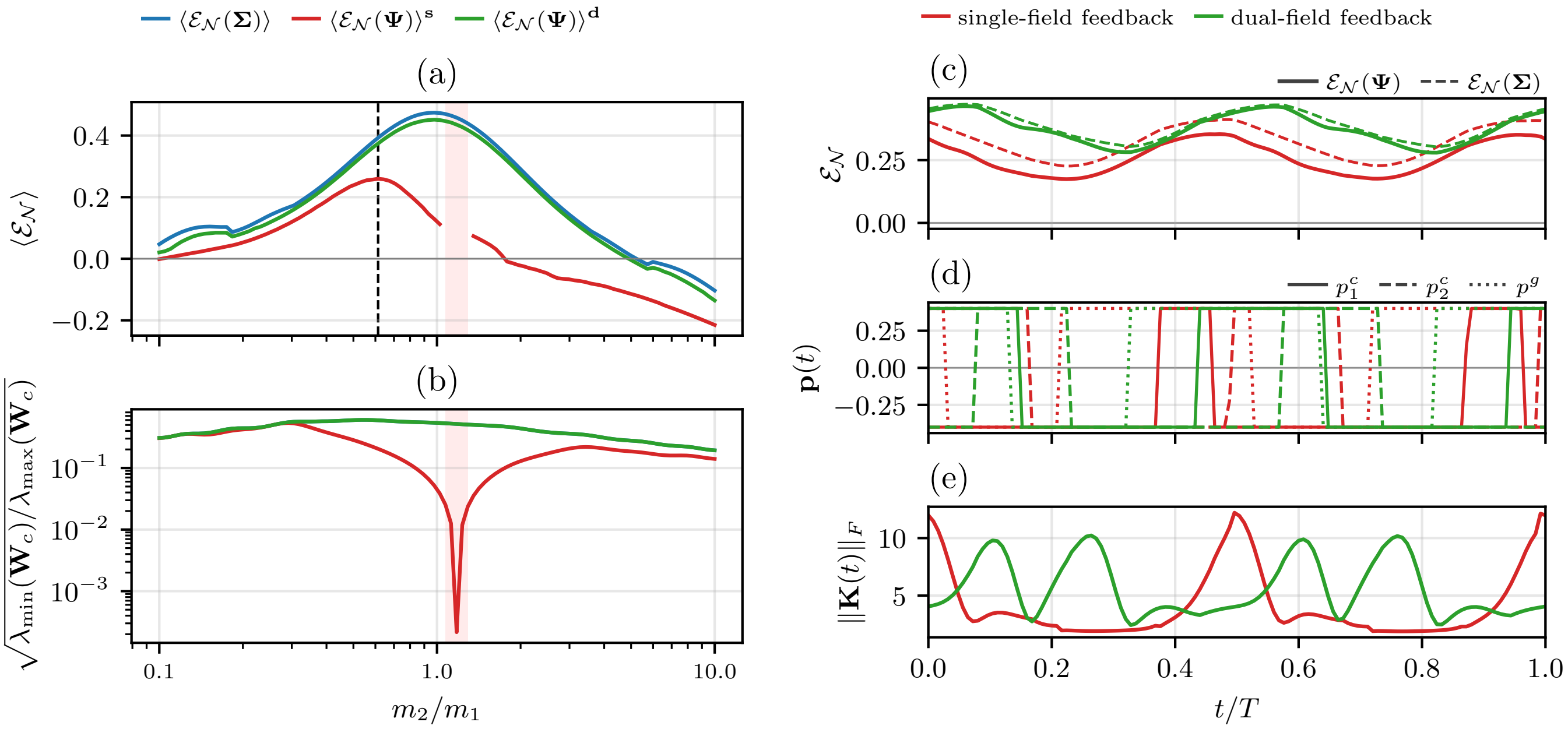

    \centering
    \begin{minipage}[t]{0.48\textwidth}
        \centering
        \input{figures/mass_ratio_integral.pgf}
    \end{minipage}
    \hfill
    \begin{minipage}[t]{0.50\textwidth}
        \centering
        \input{figures/mass_ratio_traces_integral.pgf}
    \end{minipage}
    \caption{Effect of particle mass imbalance in a two-particle system evaluated under single- and dual-field feedback configurations for the time-averaged cost \eqref{eqn:ent_cost_integral}. (a) Maximum achieved time-averaged entanglement $\ExpPhy{\lognegativity}$ for conditional state (blue solid line) as well as unconditional state under single (red line) and dual feedback (green line); the dashed line marks $m_2/m_1 \approx 0.61$, the maximum of the single-field curve. (b) Controllability measure $\sqrt{\eigmin(\cntrlGram)/\lambda_{\text{max}}(\cntrlGram)}$ of the feedback configurations (Appendix~\ref{sec:controllability}). Red-shaded regions indicate the (nearly) uncontrollable regime of the single-field feedback architecture. (c)--(e) Optimized protocols at $m_2/m_1 \approx 0.61$ over one drive period $T$ for single-field (red) and dual-field feedback (green), with the colors of (a): (c) logarithmic negativity $\lognegativity$ of the unconditional state $\unccov$ (solid) and of the conditional state $\quadcov$ (dashed), (d) modulation parameters $\modparam^{c}_{1}$ (solid), $\modparam^{c}_{2}$ (dashed) and $\modparam^{g}$ (dotted), and (e) Feedback gain as Frobenius norm of the matrix $\dynK$.}
    \label{fig:mass_inbalance}
\end{figure*}
Both processes are assumed to be Markovian and independent of each other. Their strengths are quantified by the thermal and backaction double-sided power spectral densities $\thermalpsd{,i}$ and $\backactionpsd{,i}(1+\modparam^{c}_i(t))$. For thermal decoherence, a Caldeira-Leggett type dissipator is assumed \cite{wiseman2009quantum}. This introduces the mechanical damping $\gamma_i$, which couples the system to the thermal bath. For the high-temperature limit, the Caldeira-Leggett decoherence is well approximated by the fluctuation-dissipation theorem $\thermalpsd{,i}=2m_i\boltzconst \Theta \gamma_i$ \cite{caldeira1983path} with Boltzmann's constant $\boltzconst$ and temperature $\Theta$. Following the procedure described in Section~$\ref{sec:gaussDyn}$ yields the matrices according to \eqref{eqn:dynMatrices} as
\begin{equation} \label{eqn:DoubleParticleDynamics}
\begin{array}{cl}
     \dynA_{\quadoptrans}=&  \inv{\transmatr}
     \begin{bmatrix}
        \boldsymbol{0} & \inv{\massmatr} &\\
        -\stiffnessmatr(t) & -\dampmatr
    \end{bmatrix} \transmatr,
    \\
    \dynC_{\quadoptrans}=& \begin{bmatrix}
        \invsqrt{\measimpmatr}(t) & \boldsymbol{0}\\
    \end{bmatrix}\transmatr,
    \\
    \dynQ_{\quadoptrans}=& \inv{\transmatr}
    \begin{bmatrix}
        \boldsymbol{0} & \boldsymbol{0}\\
        \boldsymbol{0} & \backactionmatr(t)+\thermalmatr\\
    
    \end{bmatrix}\invtrans{\transmatr},
    \\
    \dynB_{\quadoptrans}^{\text{s}} =& \inv{\transmatr}
    \begin{bmatrix}
        0 \\
        0 \\
        b_1 \\
        b_2
    \end{bmatrix},
    \dynB^{\text{d}}_{\quadoptrans} = \inv{\transmatr}
    \begin{bmatrix}
        0& 0\\
        0& 0 \\
        b_1& 0 \\
        0& b_2
    \end{bmatrix}, \\
    \quad \efficiencymatr =
    &\diag{\eta_1, \eta_2} \quad \dynN_{\quadoptrans} = 0.
\end{array}
\end{equation}
Thereby, we defined the matrix of damping coefficients $\dampmatr=\diag{\gamma_1,\gamma_2}$, the modulation-dependent backaction matrix $\backactionmatr(t)=\diag{\backactionpsd{,1},\backactionpsd{,2}}(\eye + \modparammatr^{c}(t))$ and the thermal decoherence matrix $\thermalmatr=\diag{\thermalpsd{,1},\thermalpsd{,2}}$. The measurement imprecision matrix results from $\matrsqrt{(\backactionmatr(t)\measimpmatr(t))}=\frac{\hbar}{2}\eye_2$ to comply with \eqref{eqn:robbertson_schroedinger_ineq}. Now we seek a modulation protocol in $\paramvec(t)=\trans{[\modparam^{c}_1(t) \quad \modparam^{c}_2(t) \quad \modparam^{g}(t)]}$ that maximizes either the peak or the period-averaged signed entanglement score $\lognegativity$. 
To comply with limits in power modulation in real experiments, the optimization problems are equipped with hard limits on the modulation parameters such that $\paramvec_{\text{min}}\leq\paramvec(t)\leq \paramvec_{\text{max}}$.

\subsection{Results}
\subsubsection{Implementation}
Based on Eqs. \eqref{eqn:CondEntOpt} and \eqref{eqn:UncEntOpt}, we transcribe the continuous-time optimal control problem (OCP) into a discrete-time formulation solvable via standard non-convex optimization solvers such as IPOPT \cite{wachter2006implementation}, implemented within the CasADi optimal control framework \cite{Andersson2019}. We employ a multiple-shooting scheme with piecewise-constant modulation inputs $\paramvec_k$, feedback gains $\dynK_k$ for \eqref{eqn:UncEntOpt}, and reduced symplectic frames $\sympbase_{2k}$ for the time-averaged cost \eqref{eqn:ent_cost_integral}. We use explicit fourth-order Runge–Kutta integration to propagate the covariance dynamics \eqref{eqn:fwrd_riccati} and \eqref{eqn:excess_lyapunov_detailed} over each shooting interval.
\begin{figure*}[t]
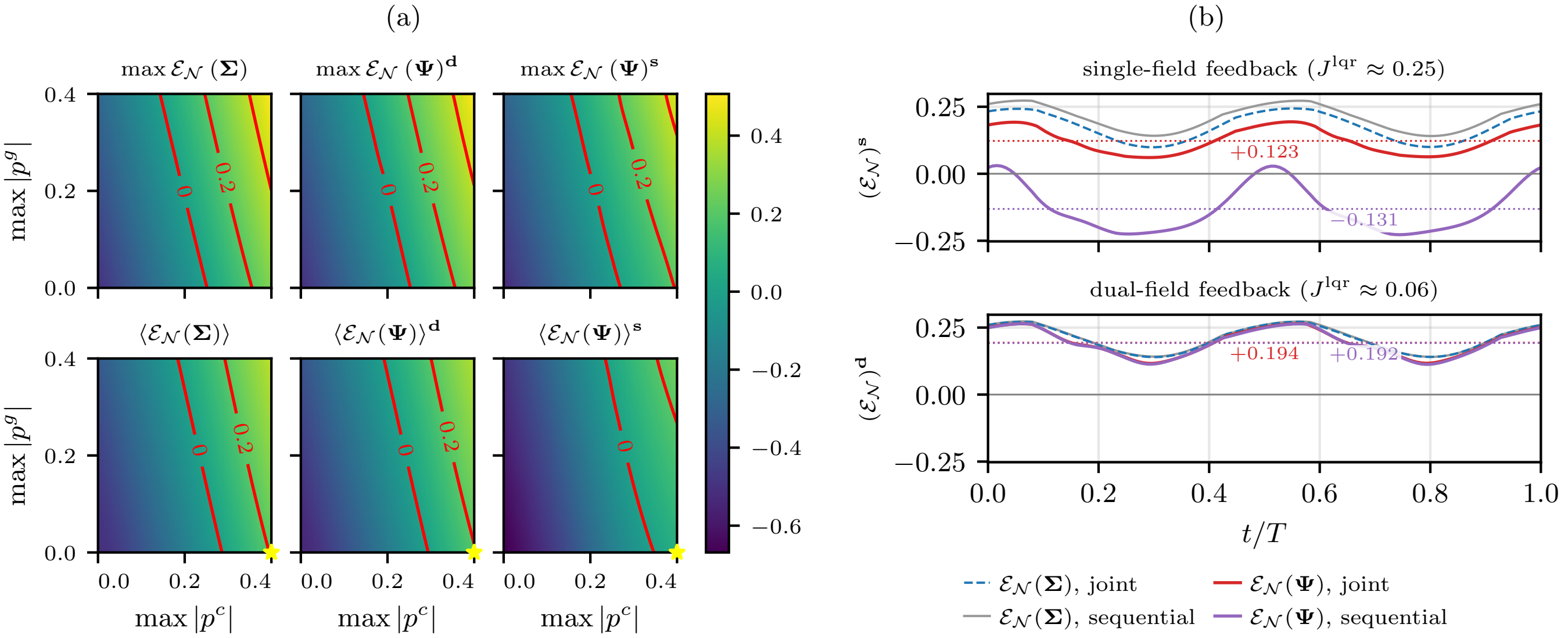

    \centering
    \begin{subfigure}[t]{0.52\textwidth}
        \centering
        \caption{}
        \input{figures/heatmap.pgf}
        \label{fig:unconditional_log_neg_heatmap}
    \end{subfigure}
    \hfill
    \begin{subfigure}[t]{0.46\textwidth}
        \centering
        \caption{}
        \input{figures/time_traces_equal.pgf}
        \label{fig:entanglement_timetraces}
    \end{subfigure}
    \caption{(a) Logarithmic negativity versus the modulation bounds $\max|\modparam^{c}|$ and $\max|\modparam^{g}|$, i.e., each point is optimized under $|\modparam^{c}_{i}(t)|\le\max|\modparam^{c}|$ and $|\modparam^{g}(t)|\le\max|\modparam^{g}|$, for the conditional state (left), the unconditional state with dual-field feedback (center), and the unconditional state with single-field feedback (right). Top row: peak logarithmic negativity \eqref{eqn:ent_cost_singular}. Bottom row: time-averaged logarithmic negativity \eqref{eqn:ent_cost_integral}. The star marks the modulation bounds at which the trajectories in (b) are evaluated. (b) Optimized conditional and unconditional logarithmic negativity trajectories optimized sequentially and jointly for time-averaged cost under single-field feedback (top) and dual-field feedback (bottom).}
    \label{fig:heatmap_timetraces}
\end{figure*}

\subsubsection{Numerical Results}
We demonstrate the efficacy of our method using system parameters well within reach of current experimental setups. We consider a two-particle system where $\Omega_0$ denotes the lower eigenfrequency for $p^{c}_i=0$ and $p^{g}=0$. We assume a reference mass $m_1 = \SI{2.8E-17}{\kilogram}$, equivalent to a silica nanosphere ($\rho=\SI{2200}{\kilogram \per \meter^3}$) of $\SI{145}{\nano \meter}$ radius and explore mass ratios $0.1m_1 \le m_2 \le 10m_1$; our framework readily accommodates arbitrary parameter combinations, and, to the best of our knowledge, the effects of mass imbalance have not been examined in the existing literature. Trap stiffnesses are set to $\stiffnessmatr=c_0\eye_2$ with $c_0=\SI{1.2E-6}{\newton \per \meter}$. We specify an interaction strength $\frac{1}{c_0}g_0=0.15$, measurement backaction noise $\backactionmatr(t)=\backactionpsd{}(\eye_2 + \modparammatr^{c}(t))$ with $\backactionpsd{}=\SI{1.37E-41}{\newton^2 \per \hertz}$. Thermal noise is modeled at room temperature ($\Theta=\SI{295}{\kelvin}$) with the same oscillator-bath coupling rate $\gamma_i=2\pi\times\SI{4.8E-7}{\hertz}$ for both particles. The thermal force noise therefore scales with the particle mass, $\thermalmatr\inv{\backactionmatr}\approx0.05\,\diag{1, m_2/m_1}$ for $\modparammatr^{c}(t)=\mathbf{0}$. The backaction noise $\backactionpsd{}$ is taken equal for both particles; its dependence on the particle size is specific to the material and not modeled here. Detection efficiencies are set to $\efficiencymatr =0.35\eye_2$, and the single-field feedback matrix is $\trans{\dynB^{\text{s}}_{\quadop}}=\trans{\textvecfour{0}{0}{1.25}{-0.75}}\times\SI{E-17}{\newton \per \volt}$, with $\dynB^{\text{d}}_{\quadop}$ constructed analogously using signs corresponding to oppositely charged particles. Finally, parameter modulations are bounded by $-0.4 \le p^{c}_{i}(t) \le 0.4$ for power modulation and $-0.4 \le p^{g}(t) \le 0.4$ for coupling modulation. The corresponding rates relative to the reference frequency $\Omega_0$ are listed in Table \ref{tab:normalized_rates} Appendix~\ref{sec:app_normalized_rates}.

We first optimize the conditional state alongside the unconditional state under single- and dual-field feedback configurations across the mass range to identify the optimal mass ratio. We use the time-averaged cost from Eq. \eqref{eqn:ent_cost_integral} here, since an experiment that integrates over many drive periods observes the period average. Figure \ref{fig:mass_inbalance}(a) shows the mass ratio scan against the achieved average logarithmic negativity. Along with the modulation, the drive period $T$ is optimized freely, so that the drive can follow the entanglement resonances as they move with the mass ratio. The time-averaged logarithmic negativity of the conditional state is maximal near equal masses ($m_2/m_1 \approx 1$).
Furthermore, under dual-field feedback, the unconditional state closely follows the conditional bound across the entire mass spectrum. Under single-field feedback, however, the unconditional state is entangled on average only for $0.1 \lesssim m_2/m_1 \lesssim 1.7$, excluding the shaded near-uncontrollable window around $m_2/m_1 \approx 1.2$, where the optimization did not converge. Its time-averaged logarithmic negativity is maximal at $m_2/m_1 \approx 0.61$.This behavior is clarified in Fig.~\ref{fig:mass_inbalance}(b), which shows the controllability measure $\sqrt{\eigmin(\cntrlGram)/\lambda_{\text{max}}(\cntrlGram)}\in[0,1]$, the square root of the ratio of the smallest to the largest eigenvalue of the controllability Gramian $\cntrlGram$ (see Appendix~\ref{sec:controllability}), for both feedback architectures. Under single-field feedback, the system loses controllability at $m_2/m_1 \approx 1.18$ and is nearly uncontrollable in the shaded window around it, whereas the dual-field feedback configuration maintains controllability across all mass ratios. The displacement of the uncontrollable region away from the symmetric point ($m_2/m_1 = 1$) originates from the unequal feedback strengths $|b_1|\neq|b_2|$ of the single field, i.e., from the unequal particle charges: the single field loses a normal mode where this mode becomes orthogonal to the mass-weighted actuator vector $\invsqrt{\massmatr}\,\trans{(b_1, b_2)}$, which for $|b_1|=|b_2|$ happens exactly at $m_2/m_1=1$. This underscores that maximizing conditional entanglement does not guarantee optimal unconditional (experimentally observable) entanglement unless controllability is explicitly incorporated into the optimization. In what follows, we select $m_2/m_1 \approx 0.61$, the maximum of the single-field curve. The corresponding single- and dual-field protocols over one drive period, with the optimized modulation parameters and the magnitude of the feedback gain, are shown in Fig.~\ref{fig:mass_inbalance}(c)--(e); at this mass ratio the unconditional state remains entangled over the entire drive period under both feedback configurations. The same study for the peak cost \eqref{eqn:ent_cost_singular} is given in Appendix~\ref{app:mass_singular}.

Next, we contrast our optimization-based methodology with traditional parameter-grid scans over drive phase and frequency \cite{poddubny2024nonequilibrium}. Rather than focusing on absolute entanglement values—which depend heavily on specific system parameters and normalization conventions—we emphasize the expansion in computational capability. Brute-force scanning over drive parameters becomes computationally intractable even for a few degrees of freedom due to exponential scaling. Jointly optimizing driving protocols and stabilizing feedback controllers via parameter sweeps is already infeasible for this setup. In contrast, our formulation solves the inverse problem, efficiently synthesizing co-optimized driving protocols and feedback laws.
This capability is demonstrated in Fig.~\ref{fig:unconditional_log_neg_heatmap}, which depicts optimized entanglement over the modulation bounds $0 \le \max|p^{c}|, \max|p^{g}| \le 0.4$ at the selected mass ratio $m_2/m_1 \approx 0.61$; each point is a separate optimization under the constraints $|p^{c}_{i}(t)| \le \max|p^{c}|$ and $|p^{g}(t)| \le \max|p^{g}|$. We compare conditional entanglement against unconditional entanglement under single- and dual-field feedback schemes. The top row shows the peak logarithmic negativity \eqref{eqn:ent_cost_singular}, while the bottom row shows time-averaged entanglement \eqref{eqn:ent_cost_integral}. The synthesized protocols generate entanglement in both conditional and unconditional states using parameters accessible in current experiments. Because drive and feedback are optimized jointly for unconditional entanglement, a large fraction of the conditional entanglement survives in the unconditional state. This holds even for single-field feedback—the architecture most readily implemented experimentally—for which, to the best of our knowledge, no protocol generating unconditional entanglement has been reported in accessible parameter regimes. Under dual-field feedback, unconditional entanglement nearly saturates the conditional bound for both peak and time-averaged metrics, i.e., the jointly optimized feedback preserves almost all of the conditional entanglement.
This result is further highlighted in Fig.~\ref{fig:entanglement_timetraces}, which displays the time evolution of logarithmic negativity at the modulation bounds marked in Fig.~\ref{fig:unconditional_log_neg_heatmap}, $\max|p^{c}| = 0.4$ and $\max|p^{g}| = 0$. We choose this test case because it eliminates coupling modulation and thus significantly reduces experimental complexity. In the first scenario, the joint optimization problem for the unconditional state described in \eqref{eqn:UncEntOpt} is solved. The second scenario shows a sequential optimization where the conditional problem \eqref{eqn:CondEntOpt} is solved first and, with its optimal solution fixed, the unconditional problem is solved for with the identical control cost budget $J^{\text{lqr}}$ as before. Intriguingly, under single-field feedback, the conditional entanglement resulting from joint optimization (blue dashed line) is weaker compared to the sequential optimization (grey solid line). On the other hand, the average unconditional entanglement of the joint optimization $\ExpPhy{\lognegativity}=0.123$ (red solid line) is much stronger than for the sequential solutions of the optimization problems $\ExpPhy{\lognegativity}=-0.131$ (purple solid line). Under dual-field feedback, however, standalone and joint conditional profiles nearly coincide. This indicates that in the under-actuated single-field feedback case, the optimizer strategically sacrifices conditional entanglement so that the joint protocol achieves maximum unconditional entanglement since excessive parametric modulations tend to excite the system beyond the stabilizing capacity of a single controller. Because dual-field feedback provides independent actuation of both degrees of freedom, no significant sacrifice of conditional entanglement occurs.

\begin{figure}[t]
    \centering
    \input{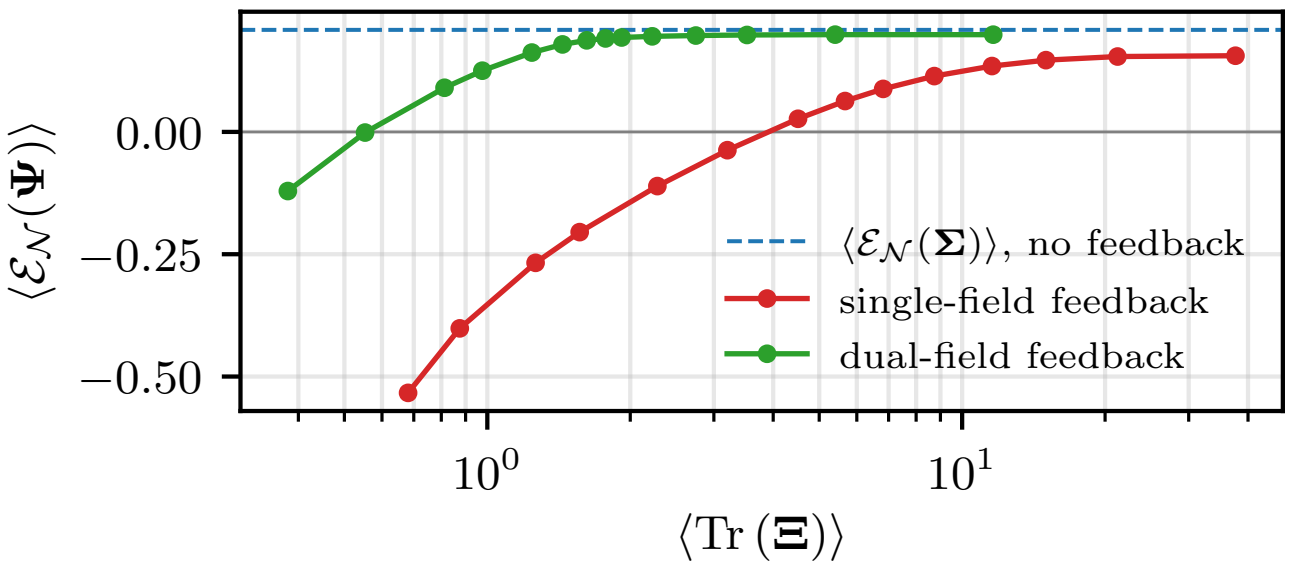}
    \caption{Trade-off between excess noise and time-averaged unconditional entanglement at the modulation bounds of Fig.~\ref{fig:entanglement_timetraces}, $\max|p^{c}| = 0.4$ and $\max|p^{g}| = 0$, for single-field (red) and dual-field feedback (green). Each point is a separate optimization with the excess-noise weight $\dynW_{\quadexp} = \alpha\,\eye$, $0 \le \alpha \le 1$. The dashed line is the conditional bound.}
    \label{fig:excess_tradeoff}
\end{figure}

How much excess noise the feedback may tolerate is set by the regularization $J^{\text{lqr}}$, and the two feedback architectures respond to it very differently. Figure~\ref{fig:excess_tradeoff} shows this at the modulation bounds of Fig.~\ref{fig:entanglement_timetraces}: the optimization is repeated with the excess-noise weight $\dynW_{\quadexp} = \alpha\,\eye$ for $0 \le \alpha \le 1$, and the achieved $\ExpPhy{\lognegativity(\unccov)}$ is plotted against the resulting period-averaged excess noise $\ExpPhy{\trace{\excov}}$. Under dual-field feedback, the unconditional entanglement saturates already at $\ExpPhy{\trace{\excov}} \approx 2$, close to the conditional bound, so suppressing the excess noise costs little entanglement. Under single-field feedback, the unconditional state is entangled on average only for $\ExpPhy{\trace{\excov}} \gtrsim 4.0$ and approaches its limit of $\ExpPhy{\lognegativity(\unccov)} \approx 0.16$ only above $\ExpPhy{\trace{\excov}} \approx 15$. Since a single actuator cannot steer the two modes independently, unconditional entanglement has to be bought with excess noise: a moderately stronger penalty on the excess noise suffices to render the single-field state separable on average, while the dual-field result is barely affected.

\subsection{Scaling to Multi-Mode Systems}
\begin{figure}[t]
    \centering
    \begin{subfigure}{0.48\textwidth}
        \centering
        \caption{}
        \def\svgwidth{\textwidth}
\begingroup%
  \makeatletter%
  \providecommand\color[2][]{%
    \errmessage{(Inkscape) Color is used for the text in Inkscape, but the package 'color.sty' is not loaded}%
    \renewcommand\color[2][]{}%
  }%
  \providecommand\transparent[1]{%
    \errmessage{(Inkscape) Transparency is used (non-zero) for the text in Inkscape, but the package 'transparent.sty' is not loaded}%
    \renewcommand\transparent[1]{}%
  }%
  \providecommand\rotatebox[2]{#2}%
  \newcommand*\fsize{\dimexpr\f@size pt\relax}%
  \newcommand*\lineheight[1]{\fontsize{\fsize}{#1\fsize}\selectfont}%
  \ifx\svgwidth\undefined%
    \setlength{\unitlength}{255.11811024bp}%
    \ifx\svgscale\undefined%
      \relax%
    \else%
      \setlength{\unitlength}{\unitlength * \real{\svgscale}}%
    \fi%
  \else%
    \setlength{\unitlength}{\svgwidth}%
  \fi%
  \global\let\svgwidth\undefined%
  \global\let\svgscale\undefined%
  \makeatother%
  \begin{picture}(1,0.61111111)%
    \lineheight{1}%
    \setlength\tabcolsep{0pt}%
    \put(0,0){\includegraphics[width=\unitlength,page=1]{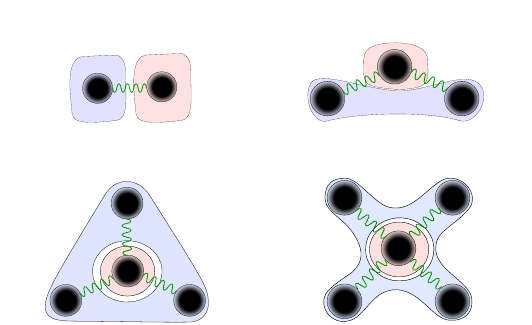}}%
    \put(0.14304824,0.5156992){\color[rgb]{0,0,0}\makebox(0,0)[lt]{\lineheight{1.25}\smash{\begin{tabular}[t]{l}$A$\end{tabular}}}}%
    \put(0.2687162,0.52098933){\color[rgb]{0,0,0}\makebox(0,0)[lt]{\lineheight{1.25}\smash{\begin{tabular}[t]{l}$B$\end{tabular}}}}%
    \put(0.71439819,0.34363666){\color[rgb]{0,0,0}\makebox(0,0)[lt]{\lineheight{1.25}\smash{\begin{tabular}[t]{l}$A$\end{tabular}}}}%
    \put(0.10448831,0.17029037){\color[rgb]{0,0,0}\makebox(0,0)[lt]{\lineheight{1.25}\smash{\begin{tabular}[t]{l}$A$\end{tabular}}}}%
    \put(0.72602149,0.22931853){\color[rgb]{0,0,0}\makebox(0,0)[lt]{\lineheight{1.25}\smash{\begin{tabular}[t]{l}$A$\end{tabular}}}}%
    \put(0.70226428,0.54607957){\color[rgb]{0,0,0}\makebox(0,0)[lt]{\lineheight{1.25}\smash{\begin{tabular}[t]{l}$B$\end{tabular}}}}%
    \put(0.2623234,0.12914331){\color[rgb]{0,0,0}\makebox(0,0)[lt]{\lineheight{1.25}\smash{\begin{tabular}[t]{l}$B$\end{tabular}}}}%
    \put(0.79004415,0.13122419){\color[rgb]{0,0,0}\makebox(0,0)[lt]{\lineheight{1.25}\smash{\begin{tabular}[t]{l}$B$\end{tabular}}}}%
  \end{picture}%
\endgroup%

        \label{fig:ent_topologies}
    \end{subfigure}
    \vspace{0.1cm} 
    \begin{subfigure}{0.48\textwidth}
        \centering
        \caption{}
        \input{figures/star_mode_scaling.pgf}
        \label{fig:mode_topology_entanglement}
    \end{subfigure}
    \vspace{-1cm}
    \caption{(a) Star topologies evaluated for entanglement optimization in $N=2$ to $5$ mode networks. The full system is bisected into subsystem $B$ (central mode) and subsystem $A$ (peripheral modes). (b) Achieved time-averaged and peak conditional and unconditional logarithmic negativity as a function of mode number $N$ for the evaluated topologies.}
    \label{fig:gesamte_abbildung}
\end{figure}

Finally, we demonstrate the scalability of our approach beyond two-mode bipartite systems by analyzing star-topology networks of $N \in \{2,3,4,5\}$ harmonic oscillator modes. A central oscillator (subsystem $B$) is coupled via linear, time-invariant interactions to $N-1$ peripheral oscillators (subsystem $A$). Time-dependent harmonic stiffnesses act as parametric control inputs to maximize bipartite entanglement between subsystem $B$ and subsystem $A$. Figure \ref{fig:ent_topologies} schematically depicts these topologies. The dynamics remain governed by Hamiltonian \eqref{eqn:mechamnical_hamil}, with a time-dependent stiffness matrix $\stiffnessmatr(t)=\stiffnessmatr_0(\eye+\modparammatr^{\text{c}}(t)) + \couplingmatr_0$ comprising a diagonal modulation matrix $\modparammatr^{\text{c}}(t)$ and a static coupling matrix $\couplingmatr_0$ adapted to each topology.
Dimensionless parameters are set to unit mass $m_i=1$, base stiffness ${c_{0}}_i=1$, and uniform coupling $g_i=0.1$, with $\hbar = 1$ and zero thermal decoherence and therefore no damping. Again, $\Omega_0$ denotes the lowest eigenfrequency of the system. System controllability is guaranteed by assigning $N$ independent feedback channels with unit gain ($b=1$). We set normalized backaction rates $\Gamma_{\text{ba},i}/\Omega_0=0.2$, detection efficiencies $\eta_i=0.5$, and modulation limits $-0.3 \le p^{\text{c}}_{i} \le 0.3$.

The resulting maximum logarithmic negativity for conditional and unconditional states across mode numbers is plotted in Fig.~\ref{fig:mode_topology_entanglement}. Maximum achievable entanglement increases with mode number, approaching saturation at higher $N$. Remarkably, across all topologies, unconditional entanglement nearly saturates the conditional bound (for both peak and time-averaged metrics). This shows that joint controller-protocol synthesis preserves nearly all of the conditional quantum correlations also in higher-dimensional multi-mode architectures.

\section{Conclusion and outlook} \label{sec:conclusion}

We have presented an optimal control method that maximizes bipartite entanglement in continuously monitored Gaussian quantum systems by optimizing parametric driving and feedback jointly, using logarithmic negativity itself as the objective function. The key step is the variational characterization of the logarithmic negativity, which is the smallest symplectic eigenvalue of the partially transposed covariance matrix, as a trace minimization problem. This turns the logarithmic negativity into a smooth objective of a deterministic optimal control problem, constrained by the Riccati differential equation of the conditional state and the Lyapunov differential equation of the excess noise. Solving the conditional and the unconditional problem within the same formulation provides an upper bound for every feedback configuration, and thus a direct measure of how much of the conditional entanglement is preserved under decoherence. 

For two directly interacting levitated nanoparticles, jointly optimized protocols can generate unconditional entanglement even in the underactuated regime with a single feedback field acting on both particles. By leveraging asymmetries in the system such as different masses, the method can enhance the achievable unconditional entanglement by circumventing limitations due to controllability and the trade-off between excess noise and entanglement. Specifically, one has to tolerate considerably more excess noise with a single feedback field to keep the state entangled. 

The method only assumes linear dynamics, a quadratic Hamiltonian and Gaussian noise, it applies to a wide range of multimode systems, independently of the platform and of the physical coupling mechanism.
We illustrated this on multimode star networks of up to five modes, where the unconditional entanglement again nearly saturates the conditional bound. This shows that the joint synthesis of drive and controller carries over to higher-dimensional architectures.
For any bipartition it certifies and maximizes entanglement through the least separable symplectic mode, and for bipartitions of one mode against the rest it maximizes the logarithmic negativity itself.

Several future directions follow naturally. For general $M\times N$ bipartitions, a variational characterization of the product of the smallest symplectic eigenvalues would extend the method from the least separable mode to the full logarithmic negativity. Since the method is not tied to optomechanics, it can be applied directly to other continuously monitored Gaussian systems, such as atomic ensembles, microwave circuits and hybrid systems, and to other quantum resources that are functions of the covariance matrix. Conceptually, it raises the question of which network topologies and coupling architectures are best suited to concentrate entanglement across a designed bipartition. On the experimental side, robustness against parameter uncertainties and the real-time implementation of the time-dependent feedback, for instance in a receding-horizon fashion, are the next steps toward observing the predicted unconditional entanglement. More broadly, the framework offers a systematic route to designing nonequilibrium protocols for quantum sensing and for tests of quantum mechanics at macroscopic scales.

\begin{acknowledgments}
We thank Markus Aspelmeyer for fruitful discussions.
\end{acknowledgments}

\section*{Data Availability}
The data that support the findings of this article are openly available~\cite{Schmerling2026Zenodo}.
The simulation source code, the configuration of every study, the input
parameters, and the formal verification of Appendix~B are available in the
same archive.

\newpage
\appendix
\section{Complementary Material}
\subsection{Phase space normalization} \label{sec:app_phase_space_normalization}
Numerical optimization requires well-conditioned numerics. Further, we want all of our dynamics to happen within a unit-free scaling. Therefore, here we describe the scaling approach we used in this work. As we deal with a set of coupled harmonic oscillators, the Hamiltonian $\hamil$ can always be written as
\begin{equation} \label{eqn:app_harm_osci_hamil}
    \hamil = \frac{1}{2}\trans{\quadop}
    \begin{bmatrix}
        \stiffnessmatr & 0 \\
        0 & \inv{\massmatr}
    \end{bmatrix}
    \quadop
\end{equation}
where $\mathbf{C}$ is the symmetric stiffness matrix and $\mathbf{M}$  is the symmetric positive definite mass matrix. To scale the system to a unit-free reference frame we introduce the symplectic transformation,
\begin{equation}
    \quadop = \transmatr\quadoptrans \quad \transmatr = 
    \begin{bmatrix}
        \sqrt{\frac{\hbar}{\Omega_0}}\invtranssqrt{\massmatr} & 0 \\
        0 & \sqrt{\hbar\Omega_0}\matrsqrt{\massmatr}
    \end{bmatrix}
\end{equation}
where we define $\massmatr=\matrsqrt{\massmatr}\transsqrt{\massmatr}$ as the Cholesky decomposition of the mass matrix. The reference frequency $\Omega_0$ can be set arbitrarily, e.g., to the lowest eigenfrequency of the oscillator system. Transforming Hamiltonian \eqref{eqn:app_harm_osci_hamil} with the transformation matrix $\transmatr$ gives
\begin{equation}
    \hamil_{\quadoptrans} = \frac{\hbar \Omega_0}{2}\trans{\quadoptrans}
    \underbrace{
        \begin{bmatrix}
            \Tilde{\stiffnessmatr} & 0 \\
            0 & \eye
        \end{bmatrix}
    }_{\hamilMatr_{\quadoptrans}}
    \quadoptrans
\end{equation}
where $\Tilde{\stiffnessmatr}=\frac{1}{\Omega^2_0}\invsqrt{\massmatr}\mathbf{C}\invtranssqrt{\massmatr}$ is a dimensionless normalized stiffness matrix. As we have transformed the canonical vector of quadratures, we also must transform our dynamic matrices from \eqref{eqn:dynMatrices} by
\begin{equation} \label{eqn:app_dynMatrices}
    \begin{array}{ll}
         \dynA_{\quadoptrans}=\sympmatr\left(\hamilMatr_{\quadoptrans} + \imagPart{\trans{\transmatr}\adj{\collapseMatr}\collapseMatr\transmatr}\right), & \dynB_{\quadoptrans}=\frac{2}{\hbar}\sympmatr\realPart{\trans{\transmatr}\hamilVec} \\
         \dynC_{\quadoptrans}=2\realPart{\collapseMatr\transmatr},& \dynN_{\quadoptrans}=\sympmatr\trans{\imagPart{\collapseMatr\transmatr}},\\
         \dynQ_{\quadoptrans}=\sympmatr \realPart{\trans{\transmatr}\adj{\collapseMatr}\collapseMatr\transmatr}\trans{\sympmatr},  & \efficiencymatr=\diag{\eta_1,\ldots,\eta_s},
    \end{array}
\end{equation}
then by replacing ($^*$ denotes elementwise complex conjugation)
\begin{equation}
    \begin{array}{ll}
       \realPart{\collapseMatr} &= \frac{1}{2}(\collapseMatr + \conj{\collapseMatr})  \\
       \imagPart{\collapseMatr} &= \frac{1}{2i}(\collapseMatr - \conj{\collapseMatr}) 
    \end{array}
\end{equation}
and the symplectic property of the transformation matrix
\begin{equation}
    \transmatr \sympmatr \trans{\transmatr} = \hbar\sympmatr
\end{equation}
we get
\begin{equation} \label{eqn:app_scaled_dynMatrices}
    \begin{array}{cclccl}
         \dynA_{\quadoptrans}&=& \inv{\transmatr}\dynA_{\quadop}\transmatr, & \dynB_{\quadoptrans} &=& \inv{\transmatr}\dynB_{\quadop} \\
         \dynC_{\quadoptrans} &=& \dynC_{\quadop}\transmatr,& \dynQ_{\quadoptrans}&=& \inv{\transmatr}\dynQ\invtrans{\transmatr}, \\
         \dynN_{\quadoptrans} &=& \inv{\transmatr}\dynN_{\quadop}, & \efficiencymatr &=& \diag{\eta_1,\ldots,\eta_s}.
    \end{array}
\end{equation}
In the normalized coordinates the canonical commutation relation reads $[\quadoptrans,\trans{\quadoptrans}]=i\sympmatr$. Accordingly, the Robertson-Schrödinger inequality \eqref{eqn:robbertson_schroedinger_ineq} becomes $\quadcov_{\quadoptrans}+\frac{i}{2}\sympmatr\succeq\mathbf{0}$ for the normalized covariance matrix, and the logarithmic negativity \eqref{eqn:logNegativity} and the costs \eqref{eq:log_neg_costs} loose the factor of $\hbar$.
Additional to the phase space normalization we have to do a time normalization to scale the time to the reference frequency $\Omega_0$. Therefore, we redefine the time differential to be $\Omega_0\dif t = \dif \tau$ and because of $\dif W_i \dif W_j=\delta_{ij}\dif t$ also the Wiener increment as $\sqrt{\Omega_0}\dif W_i =\dif V_i$ with $\dif V_i\dif V_j = \delta_{ij}\dif \tau$ such that we get the dynamics
\begin{equation} \label{app:mean_deq_normalized}
    \dif \quadoptransexp = \frac{1}{\Omega_0}\left(\dynA_{\quadoptrans}\quadoptransexp + \dynB_{\quadoptrans} \control\right)\dif \tau + \frac{1}{\sqrt{\Omega_0}}(\quadcov\trans{\dynC} - \dynN)\matrsqr{\efficiencymatr} \dif \measn 
\end{equation}
for the first statistical moment, 
\begin{equation}
    \frac{\dif}{\dif \tau} \quadcov = \frac{1}{\Omega_0}\left(\dynA\quadcov\!+\!\quadcov\trans{\dynA}\!+\!\dynQ\!-\!(\quadcov\trans{\dynC}\!-\!\dynN)\efficiencymatr\trans{(\quadcov\trans{\dynC}\!-\!\dynN)}\right)
\end{equation}
for the second statistical moment, and
\begin{equation}
    \frac{\dif}{\dif \tau} \excov = \frac{1}{\Omega_0}\left(\dynA_{\text{cl}}\excov\!+\!\excov\trans{\dynA_{\text{cl}}}\!+\!(\quadcov\trans{\dynC}\!-\!\dynN)\efficiencymatr\trans{(\quadcov\trans{\dynC}\!-\!\dynN)}\right),
\end{equation}
for the excess noise covariance. In \eqref{app:mean_deq_normalized}, $\quadoptransexp(t)=\trace{\quadoptrans\condenmatr}= \inv{\transmatr}\quadexp(t)$ denotes the normalized conditional mean.

\subsection{Normalized system parameters} \label{sec:app_normalized_rates}
The parameters of the two-particle example in the main text are given in SI units of the laboratory frame. Table~\ref{tab:normalized_rates} restates them as rates relative to the reference frequency $\Omega_0=2\pi\times\SI{34.6}{\kilo\hertz}$ for $m_2/m_1\approx0.61$. With the zero-point fluctuation $x_{\text{zpf},i}^2=\hbar/(2m_i\Omega_0)$ of particle $i$ referenced to $\Omega_0$, the backaction and thermal heating rates are $\Gamma_{\text{ba},i}=x_{\text{zpf},i}^2\backactionpsd{,i}/\hbar^2$ and $\Gamma_{\text{th},i}=x_{\text{zpf},i}^2\thermalpsd{,i}/\hbar^2$, the measurement rate is $\Gamma_{\text{meas},i}=\eta_i\,x_{\text{zpf},i}^2/(4S_{\text{imp},i})$, and $C_{\text{q}}=\Gamma_{\text{ba},i}/\Gamma_{\text{th},i}$ is the quantum cooperativity. The normalization of Appendix~\ref{sec:app_phase_space_normalization} uses the length scale $\sqrt{\hbar/(m_i\Omega_0)}=\sqrt{2}\,x_{\text{zpf},i}$, so that the vacuum variance of the normalized position is $1/2$. In these units and for $\modparammatr^{c}(t)=0$, the rates enter the normalized model as the momentum diffusion $(\dynQ_{\quadoptrans})_{p_ip_i}/\Omega_0=2(\Gamma_{\text{ba},i}+\Gamma_{\text{th},i})/\Omega_0$ and the measurement strength $(\trans{\dynC}_{\quadoptrans}\efficiencymatr\dynC_{\quadoptrans})_{q_iq_i}/\Omega_0=8\,\Gamma_{\text{meas},i}/\Omega_0$. The backaction and measurement rates depend only on the mass $m_i$ and on $\Omega_0$, so for other mass ratios they follow from $\Gamma_{\text{ba},i},\Gamma_{\text{meas},i}\propto 1/(m_i\Omega_0)$. Since $\thermalpsd{,i}=2m_i\boltzconst\Theta\gamma_i$, the thermal decoherence rate $\Gamma_{\text{th},i}=\boltzconst\Theta\gamma_i/(\hbar\Omega_0)$ does not depend on the mass, and the quantum cooperativity of the lighter particle 2 is higher by $m_1/m_2$.

All rates $\Gamma_{\text{ba},i}$, $\Gamma_{\text{th},i}$, $\Gamma_{\text{meas},i}$ and $\gamma_i$ are given in $\si{\per\second}$, as is the angular frequency $\Omega_0=\SI{2.17E5}{\per\second}$, so each ratio $\Gamma/\Omega_0$ is the corresponding rate per unit of normalized time $\tau=\Omega_0 t$, i.e., per radian of oscillation.
\begin{table*}[t]
    \caption{System parameters of the two-particle example in units of the reference frequency $\Omega_0$, for $m_2/m_1\approx0.61$. All rates are angular rates in $\si{\per\second}$.}
    \label{tab:normalized_rates}
    \centering
    \renewcommand{\arraystretch}{1.25}
    \setlength{\tabcolsep}{8pt}
    \begin{tabular}{llcc}
        \toprule
        & & particle 1 & particle 2 \\
        \midrule
        $\omega_i/\Omega_0$ & \parbox[t]{5.5cm}{\raggedright bare oscillator frequency, $\omega_i^2=(c_0+g_0)/m_i$} & 1.021 & 1.304 \\
        $g_0/(\sqrt{m_1m_2}\,\Omega_0^2)$ & \parbox[t]{5.5cm}{\raggedright coupling strength between  particles} & \multicolumn{2}{c}{0.174} \\
        $\Gamma_{\text{ba},i}/\Omega_0$ & \parbox[t]{5.5cm}{\raggedright backaction rate} & 0.049 & 0.080 \\
        $\Gamma_{\text{meas},i}/\Omega_0$ & \parbox[t]{5.5cm}{\raggedright measurement rate, $\Gamma_{\text{meas},i}=\eta_i\Gamma_{\text{ba},i}$} & 0.017 & 0.028 \\
        $\Gamma_{\text{th},i}/\Omega_0$ & \parbox[t]{5.5cm}{\raggedright thermal decoherence rate} & \multicolumn{2}{c}{0.0025} \\
        $C_{\text{q}}$ & \parbox[t]{5.5cm}{\raggedright quantum cooperativity $\Gamma_{\text{ba},i}/\Gamma_{\text{th},i}$} & 20 & 32 \\
        $\gamma_i/\Omega_0$ & \parbox[t]{5.5cm}{\raggedright mechanical damping rate} & \multicolumn{2}{c}{$\sim 10^{-11}$} \\
        \bottomrule
    \end{tabular}
\end{table*}

\subsection{Controllability of LTV systems} \label{sec:controllability}
A linear time-varying dynamic system
\begin{equation*}
    \ddt \state(t) = \dynA(t)\state(t) + \dynB(t)\control(t)
\end{equation*}
with state $\state(t)\in\Reals^{2n}$ and control signal $\control(t)\in\Reals^{m}$ and system matrix $\dynA(t)\in\Reals^{2n\times 2n}$ and input matrix $\dynB(t) \in \Reals^{2n\times m}$ defines a \textbf{completely controllable pair} $(\dynA(t), \dynB(t))$ over the timeframe $[t_0,t_1]$ if the so-called controllability Gramian
\begin{equation*}
    \cntrlGram(t_0, t_1) = \int_{t_0}^{t_1}\stateTranMtr(t_1, \tau)\dynB(\tau)\trans{\dynB}(\tau)\trans{\stateTranMtr}(t_1,\tau)\dif \tau 
\end{equation*}
defines a positive definite map. Thereby $\stateTranMtr$ is the fundamental solution matrix of the LTV system, which connects the state trajectory of an autonomous LTV system with its initial condition by
\begin{equation*}
    \state(t) = \stateTranMtr(t,t_0)\state(t_0)
\end{equation*}
and is given by the Peano-Baker series of $\dynA(t)$ \cite{lewis2017optimal}.

For the parameterized system considered here, complete controllability is a binary property and is lost only at isolated mass ratios. To quantify how close a configuration is to losing it, Fig.~\ref{fig:mass_inbalance}(b) shows $\sqrt{\eigmin(\cntrlGram)/\lambda_{\text{max}}(\cntrlGram)}\in[0,1]$, where $\cntrlGram=\cntrlGram(0,T_0)$ is evaluated for the unmodulated system ($\paramvec=\mathbf{0}$, for which $\stateTranMtr(t,\tau)=e^{\dynA(t-\tau)}$) over one nominal period $T_0=2\pi/\Omega_0$. A value of $1$ means that all directions in phase space are reached equally well, a value of $0$ that some direction cannot be reached at all; the reciprocal $1/\eigmin(\cntrlGram)$ is the control energy required to reach the worst-reachable unit direction within $T_0$. The red-shaded regions in Fig.~\ref{fig:mass_inbalance}(b) mark the mass ratios at which the distance to uncontrollability of the Popov-Belevitch-Hautus test, $\min_{\lambda}\sigma_{\text{min}}\left([\dynA-\lambda\eye,\ \dynB]\right)/\|[\dynA,\ \dynB]\|$ with $\lambda$ ranging over the eigenvalues of $\dynA$, falls below $7\times10^{-3}$. Below this empirical threshold the single-field optimizations did not converge in our tests, so these mass ratios are excluded from the single-field scans.

\subsection{Observability of LTV systems} \label{sec:observability}
A linear time-varying dynamic system
\begin{equation*}
    \ddt \state(t) = \dynA(t)\state(t) + \dynB(t)\control(t)
\end{equation*}
with output
\begin{equation*}
    \meas(t) = \dynC(t)\state(t)
\end{equation*}
with state $\state(t)\in\Reals^{2n}$, control signal $\control(t)\in\Reals^{m}$, output signal $\meas(t)\in\Reals^{s}$, system matrix $\dynA(t)\in\Reals^{2n\times 2n}$, input matrix $\dynB(t) \in \Reals^{2n\times m}$, and output matrix $\dynC(t) \in \Reals^{s\times 2n}$ defines a completely observable pair $(\dynA(t), \dynC(t))$ over the timeframe $[t_0,t_1]$ if the so-called observability Gramian
\begin{equation*}
    \obsGram(t_0, t_1) = \int_{t_0}^{t_1}\trans{\stateTranMtr}(\tau, t_0)\trans{\dynC}(\tau)\dynC(\tau)\stateTranMtr(\tau,t_0)\dif \tau 
\end{equation*}
defines a positive definite map. Thereby $\stateTranMtr$ is the fundamental solution matrix of the LTV system, which connects the state trajectory of an autonomous LTV system with its initial condition by
\begin{equation*}
    \state(t) = \stateTranMtr(t,t_0)\state(t_0)
\end{equation*}
and is given by the Peano-Baker series of $\dynA(t)$ \cite{lewis2017optimal}.

\section{Exactness of the integral cost}
\label{app:integral_cost}

We work in normalized units, with $\hbar=1$ (Appendix~\ref{sec:app_phase_space_normalization}).
Let $\theta=(\paramvec(\cdot),T)$ for the conditional problem~\eqref{eqn:CondEntOpt} and
$\theta=(\paramvec(\cdot),\dynK(\cdot),T)$ for the unconditional problem~\eqref{eqn:UncEntOpt}.
In each case, $\theta$ ranges over the admissible outer variables, including
the constraints of the corresponding problem. Fix an admissible $\theta$ with
$T>0$. Let $\cov_\star(t;\theta)$ denote $\cov(t)$ in~\eqref{eqn:CondEntOpt} or
$\unccov(t)=\cov(t)+\excov(t)$ in~\eqref{eqn:UncEntOpt}. Assume that
$\cov_\star(\cdot;\theta)$ is continuous and positive definite on $[0,T]$.
Set $\dynA_\theta(t)=\pptMatrix\cov_\star(t;\theta)\pptMatrix$. Since $\pptMatrix$ is
orthogonal and symmetric, $\dynA_\theta$ is also continuous and positive definite.

\begin{align}
  \mathcal{S}
  &=\left\{\sympbase\in\Reals^{2n\times 2}:\trans{\sympbase}\sympmatr\sympbase=\sympmatr_1\right\},
  \label{eq:appendix-frame-set}\\
  f(t,\theta,\sympbase)
  &=\trace{\trans{\sympbase}\dynA_\theta(t)\sympbase}.
  \label{eq:appendix-trace-cost}
\end{align}
Here $\sympmatr_1$ denotes the canonical symplectic matrix on the two-dimensional
column space. Write $\tilde{\sympeig}_{\min}(t;\theta)$ for the smallest symplectic
eigenvalue of $\dynA_\theta(t)$, and define the unclipped logarithmic negativity by
$\lognegativity(t;\theta)=-\log(2\tilde{\sympeig}_{\min}(t;\theta))$, as in~\eqref{eqn:logNegativity}. Let
$\mathcal{A}_\theta$ be the set of Borel-measurable trajectories
$\sympbase:[0,T]\to\mathcal{S}$ for which $\log f(t,\theta,\sympbase(t))$ is integrable.
For $\sympbase(\cdot)\in\mathcal{A}_\theta$, set
\[
  J^{\mathrm{avg}}(\theta,\sympbase(\cdot))
  =\frac{1}{T}\int_0^T\log f(t,\theta,\sympbase(t))\,\dif t.
\]

For the terminal cost~\eqref{eqn:ent_cost_singular}, the trace minimization principle~\eqref{eqn:sympeigvalopt} with
$k=1$ and the strict monotonicity of the logarithm on $(0,\infty)$ give
\[
  \min_{\sympbase\in\mathcal{S}}\log f(T,\theta,\sympbase)
  =\log(2\tilde{\sympeig}_{\min}(T;\theta))=-\lognegativity(T;\theta).
\]

\noindent\textbf{Proposition.}
For each admissible $\theta$,
\begin{equation}
  \begin{aligned}
    \min_{\sympbase(\cdot)\in\mathcal{A}_\theta} J^{\mathrm{avg}}(\theta,\sympbase(\cdot))
    &=\frac{1}{T}\int_0^T\log(2\tilde{\sympeig}_{\min}(t;\theta))\,\dif t\\
    &=-\frac{1}{T}\int_0^T \lognegativity(t;\theta)\,\dif t.
  \end{aligned}
  \label{eq:appendix-average-exact}
\end{equation}
The minimum is attained by a measurable frame trajectory. The same value
is obtained as an infimum over frames that are constant on the cells of
a finite uniform time grid, with the last cell clipped at $T$.

Let $R(\theta)=0$ for~\eqref{eqn:CondEntOpt} and let $R(\theta)=J(\excov,\dynK)^{\text{lqr}}$ be the LQR term in~\eqref{eqn:UncEntOpt}.
The joint and reduced problems have the same infimum,
\begin{equation}
  \begin{aligned}
    &\inf_{\theta,\,\sympbase(\cdot)\in\mathcal{A}_\theta}
      \bigl[J^{\mathrm{avg}}(\theta,\sympbase(\cdot))+R(\theta)\bigr]\\
    &\quad=\inf_\theta
      \left[-\frac{1}{T}\int_0^T \lognegativity(t;\theta)\,\dif t+R(\theta)\right].
  \end{aligned}
  \label{eq:appendix-joint-exact}
\end{equation}
An outer variable $\theta$ minimizes the reduced problem exactly when it
is the outer component of a joint minimizer.

\smallskip
\noindent\textit{Proof.}
For the fixed $\theta$, define
$m(t)=\log(2\tilde{\sympeig}_{\min}(t;\theta))$.
Continuity and positive definiteness on a compact interval give uniform bounds
$0<c\le C$ with $c\,\eye\preceq \dynA_\theta(t)\preceq C\,\eye$. These follow by minimizing
and maximizing $\trans{\state}\dynA_\theta(t)\state$ over $[0,T]$ and the unit sphere.
For $\sympbase=[\,\mathbf{s}_1\ \mathbf{s}_2\,]\in\mathcal{S}$, the identity $\trans{\mathbf{s}}_1\sympmatr \mathbf{s}_2=1$
and $\|\sympmatr\|_2=1$ give
\[
  1\le\|\mathbf{s}_1\|_2\|\mathbf{s}_2\|_2\le\tfrac12\|\sympbase\|_F^2.
\]
Consequently $f(t,\theta,\sympbase)\ge c\|\sympbase\|_F^2\ge 2c$. A frame consisting of an
orthonormal canonical pair has trace cost at most $2C$. By~\eqref{eqn:sympeigvalopt}, every
pointwise minimizing frame therefore lies in the same compact set
\[
  \mathcal{K}=\{\sympbase\in\mathcal{S}:\|\sympbase\|_F^2\le 2C/c\}.
\]
In particular, $m(t)=\min_{\sympbase\in\mathcal{K}}\log f(t,\theta,\sympbase)$.
The function $\log f$ is uniformly continuous on $[0,T]\times\mathcal{K}$,
so the minimum value $m$ is continuous. Indeed, the change in $m$ between
two times is bounded by the maximum change in $\log f$ at a common frame
in $\mathcal{K}$. The pointwise bound $m(t)\le\log f(t,\theta,\sympbase(t))$
then gives the lower bound in~\eqref{eq:appendix-average-exact} by integration.

For any $\varepsilon>0$, choose a grid spacing $\delta>0$ small enough that
both $\log f(\cdot,\theta,\sympbase)$, uniformly in $\sympbase\in\mathcal{K}$, and $m$ vary
by at most $\varepsilon/2$ between times less than $\delta$ apart. At each
left grid endpoint $t_i$, choose a minimizing frame $\sympbase_i\in\mathcal{K}$.
Use $\sympbase_i$ on the corresponding grid cell, assigning $T$ to its own grid
cell if it is a grid point. For $t$ in that cell,
\begin{equation}
  \log f(t,\theta,\sympbase_i)
  \le m(t_i)+\varepsilon/2
  \le m(t)+\varepsilon.
  \label{eq:appendix-grid-bound}
\end{equation}
The resulting trajectory is measurable and its integrand is bounded.
Integration proves the matching upper bound on the grid-restricted
infimum as $\varepsilon\downarrow 0$.

To prove attainment, let $G$ be the graph of the pointwise argmin in
$[0,T]\times\mathcal{K}$. It is closed, with nonempty compact fibers.
For each closed $D\subseteq\mathcal{K}$, the times for which the fiber meets
$D$ form a closed set, since this set is the projection of
$G\cap([0,T]\times D)$, which is compact. A measurable selection follows
by the following construction. Fix a dense sequence in $\mathcal{K}$ and
radii $r_j=1/(j+1)$. Starting with the entire fiber, successively intersect
it with the first closed ball of radius $r_j$ centered on the dense
sequence that still meets the preceding intersection. For each fixed
finite history and candidate ball, the test for a nonempty intersection
is a closed-set test of the preceding form. The history is countable,
so the first valid index at every stage is measurable. The nested
nonempty compact intersections have a common point, and the selected
centers converge to that point because their distances to it are at most
$r_j$. Their limit is a measurable minimizing frame. Its integrand is
bounded because the frame takes values in $\mathcal{K}$. This yields the
minimum in~\eqref{eq:appendix-average-exact}.

Finally, for each fixed $\theta$, the inner minimum in
\eqref{eq:appendix-average-exact} is attained and $R(\theta)$ is independent
of the frame. Taking the infimum over $\theta$ therefore gives
\eqref{eq:appendix-joint-exact}. The pointwise lower bound on the frame
cost and the existence of a frame attaining the inner minimum give the
stated equivalence for the outer minimizers. \hfill$\square$

For a time-independent frame $\sympbase$, the average of $\log f(t,\theta,\sympbase)$
is an upper bound on the right-hand side of~\eqref{eq:appendix-average-exact}.
Equality holds exactly when $\sympbase$ minimizes the trace at every time. The
integrand gap is continuous and nonnegative, so a positive gap at any
time gives a strictly positive integral.

\paragraph{Formal verification.}
The results in this appendix were formalized and machine-checked in
Lean~4.37.0 using mathlib. The positive time horizon and the continuity
and positive definiteness of the covariance are explicit hypotheses, as
is the cited trace minimization principle~\eqref{eqn:sympeigvalopt} for $k=1$. The Lean
formalization covers the terminal-cost identity, the compact reduction,
the grid approximation~\eqref{eq:appendix-grid-bound}, measurable
attainment in~\eqref{eq:appendix-average-exact}, the joint infimum and
optimizer equivalence in~\eqref{eq:appendix-joint-exact}, and the
equality criterion for a time-independent frame. The supplementary
material contains the Lean source, the pinned dependencies, and
instructions for reproducing the check.

\section{Mass imbalance for the peak cost} \label{app:mass_singular}
Figure~\ref{fig:mass_inbalance} optimizes the entanglement averaged over the drive period, the cost \eqref{eqn:ent_cost_integral}. Figure~\ref{fig:mass_inbalance_singular} repeats the study for the peak cost \eqref{eqn:ent_cost_singular}, with the same system parameters, modulation limits, freely optimized drive period and structure: panel (a) shows the achieved peak value $\lognegativity$ instead of the period average, panel (b) is the same controllability measure as in Fig.~\ref{fig:mass_inbalance}(b), which does not depend on the cost, and panels (c)--(e) show the optimized protocols at $m_2/m_1 \approx 0.61$, where the single-field curve in panel (a) has its maximum. The peak cost yields considerably higher values than the period average: the conditional state reaches $\lognegativity \approx 0.62$ close to equal masses, and under dual-field feedback the unconditional state stays within $0.02$ of this bound over the whole mass range. Under single-field feedback the unconditional state is entangled at every controllable mass ratio of the scan, with a broad plateau of $\lognegativity \approx 0.38$--$0.45$ for $0.3 \lesssim m_2/m_1 \lesssim 2$, interrupted only by the uncontrollable window, and its maximum at $m_2/m_1 \approx 0.61$, the same mass ratio as for the time-averaged cost. The price is that the optimizer concentrates the entanglement around the optimized instant: at $m_2/m_1 \approx 0.61$, the unconditional state under single-field feedback is entangled for only about $32\,\%$ of the drive period, whereas under dual-field feedback it remains entangled over the entire period, see Fig.~\ref{fig:mass_inbalance_singular}(c). The small kinks in panel (a) occur where the optimal drive period jumps from one entanglement resonance to another, i.e., where two resonances yield the same entanglement.
\begin{figure*}[t]
    \centering
    \begin{minipage}[t]{0.48\textwidth}
        \centering
        \input{figures/mass_ratio.pgf}
    \end{minipage}
    \hfill
    \begin{minipage}[t]{0.50\textwidth}
        \centering
        \input{figures/mass_ratio_traces.pgf}
    \end{minipage}
    \caption{Effect of particle mass imbalance for the peak cost \eqref{eqn:ent_cost_singular}, in the layout of Fig.~\ref{fig:mass_inbalance}. (a) Maximum achieved peak entanglement $\lognegativity$; the dashed line marks $m_2/m_1 \approx 0.61$, the maximum of the single-field curve. (b) Controllability measure $\sqrt{\eigmin(\cntrlGram)/\lambda_{\text{max}}(\cntrlGram)}$ of the feedback configurations (Appendix~\ref{sec:controllability}); red-shaded regions indicate the (nearly) uncontrollable regime of the single-field feedback architecture. (c)--(e) Optimized protocols at $m_2/m_1 \approx 0.61$ over one drive period $T$ for single-field (red) and dual-field feedback (green): (c) logarithmic negativity $\lognegativity$ of the unconditional state $\unccov$ (solid) and of the conditional state $\quadcov$ (dashed), (d) modulation parameters $\modparam^{c}_{1}$ (solid), $\modparam^{c}_{2}$ (dashed) and $\modparam^{g}$ (dotted), and (e) Frobenius norm of the feedback gain $\dynK$.}
    \label{fig:mass_inbalance_singular}
\end{figure*}

\newpage
\nocite{*}
\bibliography{literature}

@ARTICLE{albarelli2024pedagogical,
  title={A pedagogical introduction to continuously monitored quantum systems and measurement-based feedback},
  author={Albarelli, Francesco and Genoni, Marco G},
  journal={Physics Letters A},
  volume={494},
  pages={129260},
  year={2024},
  publisher={Elsevier}
}

@ARTICLE{genoni2016conditional,
  title={Conditional and unconditional Gaussian quantum dynamics},
  author={Genoni, Marco G and Lami, Ludovico and Serafini, Alessio},
  journal={Contemporary Physics},
  volume={57},
  number={3},
  pages={331--349},
  year={2016},
  publisher={Taylor \& Francis}
}

@ARTICLE{edwards2005optimal,
  title={Optimal quantum filtering and quantum feedback control},
  author={Edwards, Simon C and Belavkin, Viacheslav P},
  journal={arXiv preprint quant-ph/0506018},
  year={2005}
}

@ARTICLE{liang2023generalizing,
  title={On generalizing trace minimization principles},
  author={Liang, Xin and Wang, Li and Zhang, Lei-Hong and Li, Ren-Cang},
  journal={Linear Algebra and its Applications},
  volume={656},
  pages={483--509},
  year={2023},
  publisher={Elsevier}
}

@ARTICLE{simon2000peres,
  title={Peres-Horodecki separability criterion for continuous variable systems},
  author={Simon, Rajiah},
  journal={Physical Review Letters},
  volume={84},
  number={12},
  pages={2726},
  year={2000},
  publisher={APS}
}

@ARTICLE{serafini2004entanglement,
  title={Entanglement and purity of two-mode Gaussian states in noisy channels},
  author={Serafini, Alessio and Illuminati, Fabrizio and Paris, Matteo GA and De Siena, Silvio},
  journal={Physical Review A},
  volume={69},
  number={2},
  pages={022318},
  year={2004},
  publisher={APS}
}

@INCOLLECTION{belavkin1995quantum,
  title={Quantum filtering of Markov signals with white quantum noise},
  author={Belavkin, VP},
  booktitle={Quantum communications and measurement},
  pages={381--391},
  year={1995},
  publisher={Springer}
}

@ARTICLE{hofer2015entanglement,
  title={Entanglement-enhanced time-continuous quantum control in optomechanics},
  author={Hofer, Sebastian G and Hammerer, Klemens},
  journal={Physical Review A},
  volume={91},
  number={3},
  pages={033822},
  year={2015},
  publisher={APS}
}

@BOOK{jacobs2014quantum,
  title={Quantum measurement theory and its applications},
  author={Jacobs, Kurt},
  year={2014},
  publisher={Cambridge University Press}
}

@BOOK{wiseman2009quantum,
  title={Quantum measurement and control},
  author={Wiseman, Howard M and Milburn, Gerard J},
  year={2009},
  publisher={Cambridge university press}
}

@ARTICLE{zurek1993preferred,
  title={Preferred states, predictability, classicality and the environment-induced decoherence},
  author={Zurek, Wojciech H},
  journal={Progress of Theoretical Physics},
  volume={89},
  number={2},
  pages={281--312},
  year={1993},
  publisher={Oxford University Press}
}

@ARTICLE{kalman_new_1961,
	title = {New Results in Linear Filtering and Prediction Theory},
	volume = {83},
	issn = {0021-9223},
	pages = {95-108},
	number = {1},
	journal = {Journal of Basic Engineering},
	author = {Kalman, R. E. and Bucy, R. S.},
	urldate = {2024-05-13},
	date = {1961-03-01},
	langid = {english},
    year = {1961},
}

@ARTICLE{zhang2017prediction,
  title={Prediction and retrodiction with continuously monitored Gaussian states},
  author={Zhang, Jinglei and M{\o}lmer, Klaus},
  journal={Physical Review A},
  volume={96},
  number={6},
  pages={062131},
  year={2017},
  publisher={APS}
}

@ARTICLE{tebbenjohanns2019optimal,
  title={Optimal position detection of a dipolar scatterer in a focused field},
  author={Tebbenjohanns, Felix and Frimmer, Martin and Novotny, Lukas},
  journal={Physical Review A},
  volume={100},
  number={4},
  pages={043821},
  year={2019},
  publisher={APS}
}

@ARTICLE{wachter2006implementation,
  title={On the implementation of an interior-point filter line-search algorithm for large-scale nonlinear programming},
  author={W{\"a}chter, Andreas and Biegler, Lorenz T},
  journal={Mathematical programming},
  volume={106},
  number={1},
  pages={25--57},
  year={2006},
  publisher={Springer}
}

@ARTICLE{Andersson2019,
  author = {Joel A E Andersson and Joris Gillis and Greg Horn
            and James B Rawlings and Moritz Diehl},
  title = {{CasADi} -- {A} software framework for nonlinear optimization
           and optimal control},
  journal = {Mathematical Programming Computation},
  volume = {11},
  number = {1},
  pages = {1--36},
  year = {2019},
  publisher = {Springer},
}

@BOOK{horn1994topics,
  title={Topics in matrix analysis},
  author={Horn, Roger A and Johnson, Charles R},
  year={1994},
  publisher={Cambridge university press}
}

@BOOK{lewis2017optimal,
  title={Optimal and robust estimation: with an introduction to stochastic control theory},
  author={Lewis, Frank L and Xie, Lihua and Popa, Dan},
  year={2017},
  publisher={CRC press}
}

@ARTICLE{adesso2007entanglement,
  title={Entanglement in continuous-variable systems: recent advances and current perspectives},
  author={Adesso, Gerardo and Illuminati, Fabrizio},
  journal={Journal of Physics A: Mathematical and Theoretical},
  volume={40},
  number={28},
  pages={7821},
  year={2007},
  publisher={IOP Publishing}
}

@BOOK{bertsekas2012dynamic,
  title={Dynamic programming and optimal control: Volume I},
  author={Bertsekas, Dimitri},
  volume={4},
  year={2012},
  publisher={Athena scientific}
}

@ARTICLE{williamson1936algebraic,
  title={On the algebraic problem concerning the normal forms of linear dynamical systems},
  author={Williamson, John},
  journal={American journal of mathematics},
  volume={58},
  number={1},
  pages={141--163},
  year={1936},
  publisher={JSTOR}
}

@ARTICLE{rudolph2022force,
  title={Force-gradient sensing and entanglement via feedback cooling of interacting nanoparticles},
  author={Rudolph, Henning and Deli{\'c}, Uro{\v{s}} and Aspelmeyer, Markus and Hornberger, Klaus and Stickler, Benjamin A},
  journal={Physical review letters},
  volume={129},
  number={19},
  pages={193602},
  year={2022},
  publisher={APS}
}

@ARTICLE{poddubny2024nonequilibrium,
  title={Nonequilibrium entanglement between levitated masses under optimal control},
  author={Poddubny, Alexander N and Winkler, Klemens and Stickler, Benjamin A and Deli{\'c}, Uro{\v{s}} and Aspelmeyer, Markus and Zasedatelev, Anton V},
  journal={arXiv preprint arXiv:2408.06251},
  year={2024}
}

@ARTICLE{caldeira1983path,
  title={Path integral approach to quantum Brownian motion},
  author={Caldeira, Amir O and Leggett, Anthony J},
  journal={Physica A: Statistical mechanics and its Applications},
  volume={121},
  number={3},
  pages={587--616},
  year={1983},
  publisher={Elsevier}
}

@ARTICLE{magrini2021real,
  title={Real-time optimal quantum control of mechanical motion at room temperature},
  author={Magrini, Lorenzo and Rosenzweig, Philipp and Bach, Constanze and Deutschmann-Olek, Andreas and Hofer, Sebastian G and Hong, Sungkun and Kiesel, Nikolai and Kugi, Andreas and Aspelmeyer, Markus},
  journal={Nature},
  volume={595},
  number={7867},
  pages={373--377},
  year={2021},
  publisher={Nature Publishing Group UK London}
}

@ARTICLE{weedbrook2012gaussian,
  title={Gaussian quantum information},
  author={Weedbrook, Christian and Pirandola, Stefano and Garc{\'\i}a-Patr{\'o}n, Ra{\'u}l and Cerf, Nicolas J and Ralph, Timothy C and Shapiro, Jeffrey H and Lloyd, Seth},
  journal={Reviews of modern physics},
  volume={84},
  number={2},
  pages={621--669},
  year={2012},
  publisher={APS}
}

@BOOK{mirsky2012introduction,
  title={An introduction to linear algebra},
  author={Mirsky, Leonid},
  year={2012},
  publisher={Courier Corporation}
}

@article{bhatia2015symplectic,
  title={On symplectic eigenvalues of positive definite matrices},
  author={Bhatia, Rajendra and Jain, Tanvi},
  journal={Journal of Mathematical Physics},
  volume={56},
  number={11},
  year={2015},
  publisher={AIP Publishing}
}

@BOOK{teschl2014mathematical,
  title={Mathematical methods in quantum mechanics},
  author={Teschl, Gerald},
  volume={157},
  year={2014},
  publisher={American Mathematical Soc.}
}

@ARTICLE{son2021computing,
  title={Computing symplectic eigenpairs of symmetric positive-definite matrices via trace minimization and Riemannian optimization},
  author={Son, Nguyen Thanh and Absil, P-A and Gao, Bin and Stykel, Tatjana},
  journal={SIAM Journal on Matrix Analysis and Applications},
  volume={42},
  number={4},
  pages = {1732-1757},
  year={2021},
  publisher={SIAM}
}

@article{lami2018gaussian,
  title={Gaussian entanglement revisited},
  author={Lami, Ludovico and Serafini, Alessio and Adesso, Gerardo},
  journal={New Journal of Physics},
  volume={20},
  number={2},
  pages={023030},
  year={2018},
  publisher={IOP Publishing}
}

@article{horovitz2026parametric,
  title={Parametric resonant enhancement of motional entanglement under optimal control: An analytical study},
  author={Horovitz, Gad and Poddubny, Alexander N},
  journal={Physical Review A},
  volume={113},
  number={5},
  pages={053521},
  year={2026},
  publisher={APS}
}

@book{anderson2005optimal,
  title={Optimal filtering},
  author={Anderson, Brian DO and Moore, John B},
  year={2005},
  publisher={Courier Corporation}
}

@article{winkler2025steady,
  title={Steady-state entanglement of interacting masses in free space through optimal feedback control},
  author={Winkler, Klemens and Zasedatelev, Anton V and Stickler, Benjamin A and Deli{\'c}, Uro{\v{s}} and Deutschmann-Olek, Andreas and Aspelmeyer, Markus},
  journal={Physical Review Research},
  volume={7},
  number={4},
  pages={043298},
  year={2025},
  publisher={APS}
}

@article{bose2017spin,
  title={Spin entanglement witness for quantum gravity},
  author={Bose, Sougato and Mazumdar, Anupam and Morley, Gavin W and Ulbricht, Hendrik and Toro{\v{s}}, Marko and Paternostro, Mauro and Geraci, Andrew A and Barker, Peter F and Kim, MS and Milburn, Gerard},
  journal={Physical Review Letters},
  volume={119},
  number={24},
  pages={240401},
  year={2017}
}

@article{marletto2017gravitationally,
  title={Gravitationally induced entanglement between two massive particles is sufficient evidence of quantum effects in gravity},
  author={Marletto, Chiara and Vedral, Vlatko},
  journal={Physical Review Letters},
  volume={119},
  number={24},
  pages={240402},
  year={2017}
}

@article{kotler2021direct,
  title={Direct observation of deterministic macroscopic entanglement},
  author={Kotler, Shlomi and Peterson, Gabriel A and Shojaee, Ezad and Lecocq, Florent and Cicak, Katarina and Kwiatkowski, Alex and Geller, Shawn and Glancy, Scott and Knill, Emanuel and Simmonds, Raymond W and Aumentado, Jos{\'e} and Teufel, John D},
  journal={Science},
  volume={372},
  number={6542},
  pages={622--625},
  year={2021}
}

@article{mercier2021quantum,
  title={Quantum mechanics--free subsystem with mechanical oscillators},
  author={Mercier de L{\'e}pinay, Laure and Ockeloen-Korppi, Caspar F and Woolley, Matthew J and Sillanp{\"a}{\"a}, Mika A},
  journal={Science},
  volume={372},
  number={6542},
  pages={625--629},
  year={2021}
}

@article{delic2020cooling,
  title={Cooling of a levitated nanoparticle to the motional quantum ground state},
  author={Deli{\'c}, Uro{\v{s}} and Reisenbauer, Manuel and Dare, Kahan and Grass, David and Vuleti{\'c}, Vladan and Kiesel, Nikolai and Aspelmeyer, Markus},
  journal={Science},
  volume={367},
  number={6480},
  pages={892--895},
  year={2020}
}

@article{tebbenjohanns2021quantum,
  title={Quantum control of a nanoparticle optically levitated in cryogenic free space},
  author={Tebbenjohanns, Felix and Mattana, M Luisa and Rossi, Massimiliano and Frimmer, Martin and Novotny, Lukas},
  journal={Nature},
  volume={595},
  number={7867},
  pages={378--382},
  year={2021}
}

@article{rieser2022tunable,
  title={Tunable light-induced dipole-dipole interaction between optically levitated nanoparticles},
  author={Rieser, Jakob and Ciampini, Mario A and Rudolph, Henning and Kiesel, Nikolai and Hornberger, Klaus and Stickler, Benjamin A and Aspelmeyer, Markus and Deli{\'c}, Uro{\v{s}}},
  journal={Science},
  volume={377},
  number={6609},
  pages={987--990},
  year={2022}
}

@article{mancini2007optimal,
  title={Optimal control of entanglement via quantum feedback},
  author={Mancini, Stefano and Wiseman, Howard M},
  journal={Physical Review A},
  volume={75},
  number={1},
  pages={012330},
  year={2007}
}

@article{serafini2010determination,
  title={Determination of maximal Gaussian entanglement achievable by feedback-controlled dynamics},
  author={Serafini, Alessio and Mancini, Stefano},
  journal={Physical Review Letters},
  volume={104},
  number={22},
  pages={220501},
  year={2010}
}

@article{mari2009gently,
  title={Gently modulating optomechanical systems},
  author={Mari, Andrea and Eisert, Jens},
  journal={Physical Review Letters},
  volume={103},
  number={21},
  pages={213603},
  year={2009}
}

@article{farace2012enhancing,
  title={Enhancing quantum effects via periodic modulations in optomechanical systems},
  author={Farace, Alessandro and Giovannetti, Vittorio},
  journal={Physical Review A},
  volume={86},
  number={1},
  pages={013820},
  year={2012}
}

@article{rossi2018measurement,
  title={Measurement-based quantum control of mechanical motion},
  author={Rossi, Massimiliano and Mason, David and Chen, Junxin and Tsaturyan, Yeghishe and Schliesser, Albert},
  journal={Nature},
  volume={563},
  number={7729},
  pages={53--58},
  year={2018}
}

@article{julsgaard2001experimental,
  title={Experimental long-lived entanglement of two macroscopic objects},
  author={Julsgaard, Brian and Kozhekin, Alexander and Polzik, Eugene S},
  journal={Nature},
  volume={413},
  number={6854},
  pages={400--403},
  year={2001}
}

@article{thomas2021entanglement,
  title={Entanglement between distant macroscopic mechanical and spin systems},
  author={Thomas, Rodrigo A and Parniak, Micha{\l} and {\O}stfeldt, Christoffer and M{\o}ller, Christoffer B and B{\ae}rentsen, Christian and Tsaturyan, Yeghishe and Schliesser, Albert and Appel, J{\"u}rgen and Zeuthen, Emil and Polzik, Eugene S},
  journal={Nature Physics},
  volume={17},
  number={2},
  pages={228--233},
  year={2021}
}

@article{flurin2012generating,
  title={Generating entangled microwave radiation over two transmission lines},
  author={Flurin, Emmanuel and Roch, Nicolas and Mallet, Fran{\c{c}}ois and Devoret, Michel H and Huard, Benjamin},
  journal={Physical Review Letters},
  volume={109},
  number={18},
  pages={183901},
  year={2012}
}

@article{whittle2021approaching,
  title={Approaching the motional ground state of a 10-kg object},
  author={Whittle, Chris and Hall, Evan D and Dwyer, Sheila and others},
  journal={Science},
  volume={372},
  number={6548},
  pages={1333--1336},
  year={2021}
}

@article{werner2001bound,
  title   = {Bound entangled {G}aussian states},
  author  = {Werner, Reinhard F. and Wolf, Michael M.},
  journal = {Physical Review Letters},
  volume  = {86},
  number  = {16},
  pages   = {3658},
  year    = {2001}
}

@article{plenio2005logarithmic,
  title   = {Logarithmic negativity: A full entanglement monotone that is not convex},
  author  = {Plenio, Martin B.},
  journal = {Physical Review Letters},
  volume  = {95},
  number  = {9},
  pages   = {090503},
  year    = {2005}
}

@article{dago2024stabilizing,
  title={Stabilizing nanoparticles in the intensity minimum: feedback levitation on an inverted potential},
  author={Dago, Salamb{\^o} and Rieser, Jakob and Ciampini, Mario A and Mlyn{\'a}{\v{r}}, Vojtech and Kugi, Andreas and Aspelmeyer, Markus and Deutschmann-Olek, A and Kiesel, Nikolai},
  journal={Optics Express},
  volume={32},
  number={25},
  pages={45133--45141},
  year={2024},
  publisher={Optica Publishing Group}
}

@article{mlynavr2026feedback,
  title={Feedback stabilization of a nanoparticle at the intensity minimum of an optical double-well potential},
  author={Mlyn{\'a}{\v{r}}, Vojt{\v{e}}ch and Dago, Salamb{\^o} and Rieser, Jakob and Ciampini, Mario A and Aspelmeyer, Markus and Kiesel, Nikolai and Kugi, Andreas and Deutschmann-Olek, Andreas},
  journal={Control Engineering Practice},
  volume={168},
  pages={106665},
  year={2026},
  publisher={Elsevier}
}

@misc{Schmerling2026Zenodo,
  author    = {Schmerling, Kaspar and Winkler, Klemens and Deli{\'c}, Uro{\v{s}} and
               Kugi, Andreas and Deutschmann-Olek, Andreas},
  title     = {Code and data for: Optimal nonequilibrium state preparation for
               bipartite Gaussian entanglement},
  publisher = {Zenodo},
  year      = {2026},
  doi       = {10.5281/zenodo.25497915},
  url       = {https://doi.org/10.5281/zenodo.25497915}
}

\end{document}